\documentclass[12pt,reqno]{amsart}
\usepackage[T1]{fontenc}
\usepackage{lmodern}
\usepackage{amsmath,amssymb,amsfonts,mathtools}
\usepackage{amsthm}
\usepackage[margin=1.1in]{geometry}
\usepackage{microtype}
\usepackage{enumitem}
\setlist[enumerate]{font=\upshape}
\usepackage{booktabs}
\usepackage{listings}
\usepackage{graphicx}
\usepackage{needspace}
\usepackage{xcolor}
\usepackage{etoolbox}
\usepackage{tikz}
\usetikzlibrary{arrows.meta,positioning}
\usepackage[colorlinks=true,linkcolor=blue,urlcolor=blue,citecolor=red]{hyperref}
\usepackage[capitalize]{cleveref}

\makeatletter
\patchcmd{\subsection}{\normalfont\bfseries}
  {\normalfont\bfseries\color{black}}{}
  {\PackageError{main-ppt3}{Could not preserve subsection heading color}{}}
\makeatother
\makeatletter
\newdimen\toc@numwd \toc@numwd=3em
\newcommand{\toc@dots}{\nobreak\hskip.6em\leaders\hbox to.7em{\hss.\hss}\hfill\hskip.2em}
\renewcommand{\tocsection}[3]{%
  \@ifnotempty{#2}{\hbox to\toc@numwd{\ignorespaces#1 #2.\hfil}}#3}

\def\@tocpagenum#1{\hss #1}
\def\@tocline#1#2#3#4#5#6#7{\relax
  \ifnum #1>\c@tocdepth
  \else
    \par
    \ifnum #1<2 \addpenalty\@secpenalty \fi
    \addvspace{#2}%
    \begingroup \hyphenpenalty\@M
    \@ifempty{#4}{%
      \@tempdima\csname r@tocindent\number#1\endcsname\relax
    }{%
      \@tempdima#4\relax
    }%
    \toc@numwd\@tempdima
    \parindent\z@ \leftskip#3\relax \advance\leftskip\@tempdima
    \rightskip\@pnumwidth plus4em \parfillskip-\@pnumwidth
    #5\leavevmode\hskip-\@tempdima #6\nobreak
    \ifnum #1<2 \hfill \else \toc@dots \fi
    \nobreak\hbox to\@pnumwidth{\@tocpagenum{#7}}\par
    \ifnum #1<2 \nobreak \fi
    \endgroup
  \fi}
\def\l@section{\@tocline{1}{.55em}{0pt}{1.6em}{\bfseries}}
\def\l@subsection{\@tocline{2}{0pt}{1.6em}{2.5em}{}}
\def\l@subsubsection{\@tocline{3}{0pt}{4.1em}{3.2em}{\small}}
\makeatother
\makeatletter
\def\upref@star#1#2{\textup{#1*{#2}}}
\def\upref@nostar#1#2{\textup{#1{#2}}}
\AtBeginDocument{%
  \let\origcref\cref
  \let\origCref\Cref
  \let\origref\ref
  \protected\def\cref{\@ifstar{\upref@star\origcref}{\upref@nostar\origcref}}%
  \protected\def\Cref{\@ifstar{\upref@star\origCref}{\upref@nostar\origCref}}%
  \protected\def\ref{\@ifstar{\upref@star\origref}{\upref@nostar\origref}}%
}
\makeatother
\allowdisplaybreaks[1]
\newtheorem{theorem}{Theorem}[section]
\newtheorem{proposition}[theorem]{Proposition}
\newtheorem{lemma}[theorem]{Lemma}
\newtheorem{corollary}[theorem]{Corollary}
\theoremstyle{definition}
\newtheorem{definition}[theorem]{Definition}
\newtheorem{remark}[theorem]{Remark}
\newtheorem{example}[theorem]{Example}

\numberwithin{equation}{section}

\newcommand{\C}{\mathbb C}
\newcommand{\R}{\mathbb R}
\newcommand{\M}[1]{\mathcal M_{#1}(\C)}
\newcommand{\Msa}[1]{\mathcal M^{\mathrm{sa}}_{#1}(\C)}

\newcommand{\CP}{\mathcal{CP}}
\newcommand{\coCP}{\mathrm{co}\mathcal{CP}}
\newcommand{\PPT}{\mathcal{PPT}}

\newcommand{\EB}{\mathcal{EB}}
\newcommand{\TCP}{\mathsf{TCP}}
\newcommand{\TCOP}{\mathsf{TCOP}}

\newcommand{\DEC}{\mathcal{DEC}}
\newcommand{\POS}{\mathcal{POS}}
\newcommand{\PSD}{\mathsf{PSD}}
\newcommand{\LocEB}{\mathcal L^{\mathrm{EB}}}
\newcommand{\LocPSD}{\mathsf{LocPSD}}
\newcommand{\LocPOS}{\mathcal L^{\mathrm{POS}}}
\newcommand{\WEB}{\mathcal W^{\mathrm{EB}}}
\newcommand{\WPOS}{\mathcal W^{\mathrm{POS}}}

\newcommand{\LocTCP}{\mathsf{LocTCP}}
\newcommand{\LocTCOP}{\mathsf{LocTCOP}}
\newcommand{\V}{\mathcal V}

\newcommand{\one}{\mathbf 1}
\newcommand{\trans}{\mathsf T}
\newcommand{\ket}[1]{\lvert #1\rangle}
\newcommand{\bra}[1]{\langle #1\rvert}
\newcommand{\proj}[1]{\ket{#1}\bra{#1}}
\newcommand{\ketbra}[2]{\ket{#1}\bra{#2}}
\newcommand{\braket}[2]{\langle #1\vert #2\rangle}
\DeclareMathOperator{\Tr}{Tr}
\DeclareMathOperator{\diag}{diag}
\DeclareMathOperator{\Diag}{Diag}
\newcommand{\off}[1]{\mathring{#1}}
\newcommand{\dg}[1]{\operatorname{dg}(#1)}

\DeclareMathOperator{\id}{id}

\DeclareMathOperator{\Ad}{Ad}
\DeclareMathOperator{\dist}{dist}
\DeclareMathOperator{\girth}{girth}
\DeclareMathOperator{\ph}{ph}
\newcommand{\atom}[2]{\mathsf a(#1,#2)}
\newcommand{\Mreal}[1]{\mathcal M_{#1}(\R)}
\newcommand{\Mrealsa}[1]{\mathcal M^{\mathrm{sa}}_{#1}(\R)}
\newcommand{\PSDC}{\PSD}
\newcommand{\PSDR}{\PSD^{\R}}
\newcommand{\EWP}{\mathsf{EWP}}

\newcommand{\supp}[1]{\sigma(#1)}
\DeclareMathOperator{\Span}{span}
\DeclareMathOperator{\abs}{abs}
\newcommand{\norm}[1]{\|#1\|}
\newcommand{\tnorm}[1]{\|#1\|_1}
\newcommand{\lammin}{\lambda_{\min}}
\newcommand{\lammax}{\lambda_{\max}}
\newcommand{\PhiT}[1]{\Phi_{#1}}
\newcommand{\Choi}[1]{J(#1)}
\newcommand{\ChoiT}[1]{X(#1)}
\newcommand{\ptrans}{\Gamma}
\newcommand{\Deps}{D_\varepsilon}
\newcommand{\DOgrp}{\mathcal{D}O}
\newcommand{\twirl}{\mathcal T}
\newcommand{\emb}{\iota}
\newcommand{\Cl}[1]{\Delta_{#1}}

\newcommand{\restr}[2]{#1[#2]}
\newcommand{\pairJ}[2]{\langle #1,#2\rangle_J}
\newcommand{\Cmp}[1]{\mathcal M(#1)}
\newcommand{\dual}{^{\circ}}
\newcommand{\bidual}{^{\circ\circ}}
\newcommand{\cpow}[1]{^{\circ#1}}

\newcommand{\realign}{\mathcal R}
\newcommand{\wfn}{w_2}
\newcommand{\Phidep}{\Phi_{\lambda,\mu}}
\newcommand{\PhiNP}{\tilde\Phi}
\newcommand{\PhiCh}{\Phi_{\mathrm{Ch}}}
\newcommand{\LPS}[2]{X^{#1,#2}}
\DeclareMathOperator{\PSL}{PSL}
\newcommand{\legendre}[2]{\bigl(\frac{#1}{#2}\bigr)}
\newcommand{\MaxCut}{\textsc{Max--Cut}}

\newcommand{\llm}{%
  \bgroup\color{brown}%
  \hypersetup{allcolors=brown}%
  \let\llmOpeningBrace=%
}

\newcommand{\la}{\langle}
\newcommand{\ra}{\rangle}

\title{Factor widths and compositions of DOC maps}

\author{Aabhas Gulati}
\email{aabhas@cwi.nl}
\address{Centrum Wiskunde \& Informatica (CWI), Science Park 123, 1098 XG Amsterdam, The Netherlands}

\author{Ion Nechita}
\email{ion.nechita@univ-tlse3.fr}
\address{Laboratoire de Physique Théorique, Université de Toulouse, CNRS, France}

\author{Sang-Jun Park}
\email{sjpark@whu.edu.cn}
\address{School of Mathematics and Statistics, Wuhan University, 
430070, Wuhan, Hubei, China}

\begin{document}
\begin{abstract}
We study the compositions of linear maps that are covariant under the action of the diagonal orthogonal group, particularly the entanglement breaking indices of the linear maps. These diagonal orthogonal covariant (DOC) maps form an $O(d^2)$-parameter family which covers various classes of linear maps considered in the literature, and are parametrized by matrix triples. Moreover, the entanglement breaking property corresponds to triplewise complete positivity (TCP) of the triple, while positivity corresponds to triplewise copositivity (TCOP). We first generalize the notion of factor width to TCP/TCOP triples, and characterize the width $2$ case; we also introduce the dual notions. We show that these factor width $2$ cones (and their duals) give four interesting classes of DOC maps, called $2$-local positive, $2$-local entanglement breaking, width-$2$ entanglement breaking, and width-$2$ positive. We use the width $2$ characterization to show that compositions of three PPT DOC linear maps are entanglement breaking (and are even width-$2$). In fact, we show that, except for the middle map, we can choose the other maps to be $2$-local entanglement breaking, a weaker property than PPT. The $2$-local entanglement breaking maps have entanglement breaking index at most $4$, which is shown to be optimal.
Finally, we show that compositions of two PPT DOC maps have unbounded factor width, even when they are entanglement breaking.
\end{abstract}
\maketitle

\vspace{-10pt}
\begingroup
\normalfont\Small
\begin{list}{}{\labelwidth0pt \leftmargin3pc \rightmargin\leftmargin
  \itemindent0pt \topsep0pt \partopsep0pt \parsep0pt plus 1pt}
\item[\hskip\labelsep\scshape AI statement.]
Most of the initial proofs of the results presented in this article were
found with the assistance of frontier LLM models. Once the results were
obtained, we rewrote the whole text to simplify them as much as possible
and to improve the presentation.
\end{list}
\endgroup
\medskip

{\hypersetup{linkcolor=black}\tableofcontents}

\section{Introduction}\label{sec:introduction}

Let $\M{d}$ be the algebra of $d \times d$ complex matrices, and let $\PSDC_d$ be the cone of positive semidefinite matrices in $\M{d}$. Let $\DOgrp_d$ denote the group of diagonal orthogonal matrices, that is, of the diagonal matrices in $\M{d}$ with diagonal entries $\pm1$. A linear map $\Phi:\M{d} \to \M{d}$ is called \emph{diagonal orthogonal covariant} (DOC) \cite{singh2021diagonal} if
\[
 \Ad_{O} \circ \Phi = \Phi \circ \Ad_{O} \qquad \text{for all } O \in \DOgrp_d,
\]
where $\Ad_{O}(X) := O X O^{*}$ is the conjugation by $O$. The composition of two DOC maps is again DOC, due to this symmetry property. Moreover, DOC maps have a very special structure: they are parametrized by triples $(A,B,C)$ of $d \times d$ matrices with a common diagonal,
\begin{equation}\label{eq:doc-intro}
 \PhiT{A,B,C}(X)=\Diag(A\diag X)+\off{B}\odot X +\off{C}\odot X^{\trans},
\end{equation}
where $\diag X$ is the vector of diagonal entries of $X$, $\Diag(v)$ is the diagonal matrix with diagonal $v$, $\off{B}$ is the matrix $B$ with its diagonal entries set to zero, and $\odot$ is the entrywise product.

Recall that a linear map $\Phi:\M{d_1}\to\M{d_2}$ is called

\begin{itemize}
    \item \textbf{positive} if $\Phi(X) \in \PSDC_{d_2}$ for every $X \in \PSDC_{d_1}$;

    \item \textbf{completely positive} if $\id_n \otimes \Phi : \M{n} \otimes \M{d_1} \to \M{n} \otimes \M{d_2}$ is a positive map for all $n \in \mathbb{N}$, where $\id_n$ denotes the identity map on $\M{n}$;

    \item \textbf{completely copositive} if $\Phi\circ\trans$ is completely positive, where $\trans$ denotes the matrix transposition $X\mapsto X^{\trans}$ in the computational basis (the definition does not depend on this choice);

    \item \textbf{PPT} if it is both completely positive and completely copositive;

    \item \textbf{entanglement breaking} if, for every $n\in\mathbb{N}$ and every positive semidefinite matrix $X \in \M{n} \otimes \M{d_1}$, the matrix $(\id_{n} \otimes \Phi)(X)$ is separable, i.e., it belongs to the convex cone generated by the product matrices $P \otimes Q$ with $P \in \PSDC_{n}$ and $Q \in \PSDC_{d_2}$.
\end{itemize}

In \cite{PPTsq}, Christandl conjectured that the composition of two PPT maps is always entanglement breaking; this is known as the \emph{PPT squared conjecture}, and it is closely related to entanglement swapping and to the limitations of quantum key repeaters \cite{bauml2015limitations,christandl2017private}. It was shown in \cite{Christandl2018, Chen2019} that the composition of two PPT maps on $\M{3}$ is entanglement breaking. Recently, a preprint by OpenAI \cite{openai2026ppt2} has claimed a disproof of this conjecture, by constructing two PPT maps on $\M{10}$ whose composition, which factors through $\M{6}$, is not entanglement breaking; the same preprint also constructs a trace-preserving PPT map on $\M{21}$ whose square is not entanglement breaking. A natural weakening, the \emph{PPT cubed} conjecture \cite{park2026every}, asks whether the composition of three PPT maps is always entanglement breaking. This weakening fails as well, and so does the PPT$^k$ conjecture for every $k$: for every $k$ there is a unital PPT channel $\Phi$ such that $\Phi^k$ is not entanglement breaking \cite{correia2026ppt3,correia2026pptk}. In this article, we are interested in these questions for DOC linear maps:

\begin{center}
    \emph{Is the composition of two PPT diagonal orthogonal covariant maps entanglement breaking?}
\end{center}

Singh and Nechita conjectured a positive answer \cite[Conjecture~5.1]{singh2022ppt}. The answer is in fact negative: in the companion paper \cite{gulati2026high}, we show that there are two PPT DOC channels on $\M{22\,950}$, in a common basis, whose composition is not entanglement breaking. In this article, we prove that the corresponding statement for three maps holds, so three factors suffice and, for possibly different factors, are necessary. We also show that the method behind our proof cannot handle two maps, even when their composition is entanglement breaking.
More precisely, we extend and generalize the techniques of \cite{singh2022ppt} to show that the composition of \emph{three} PPT maps in the DOC class is entanglement breaking; in fact, we show that such a composition $\Phi$ has a decomposition
\[
 \Phi(X) =\sum^K_{k=1} \Tr(M_k X)\,\sigma_k ,
\]
where, for every $k$, the positive semidefinite matrices $M_k$ and $\sigma_k$ are supported on a common set of at most two coordinates. In particular, all these matrices have factor width $2$; in the terminology of multilevel coherence \cite{ringbauer2018certification}, they are $2$-incoherent.

\subsection{Motivation and past results}

The study of compositions of when linear maps become entanglement breaking is a way of quantifying how ``noisy'' the physical process associated to the map is. An entanglement breaking map \cite{horodecki2003entanglement} destroys all entanglement when acting on a subsystem; equivalently, it has the measure-and-prepare form $X\mapsto\sum_k\Tr(M_kX)\,\sigma_k$ with positive semidefinite matrices $M_k$ and $\sigma_k$. In particular, it transmits no \emph{quantum} information. Every entanglement breaking map is completely positive and completely copositive, that is, PPT. Any PPT map from qubits to qutrits is entanglement breaking \cite{peres1996separability,horodecki1996separability,woronowicz1976positive}; in higher dimensions there exist PPT maps that are not entanglement breaking \cite{horodecki1997separability}. Such maps are nevertheless very noisy: they have zero quantum capacity \cite{smith2012detecting}.

The diagonal orthogonal covariant (DOC) linear maps form an important class of linear maps studied in recent years \cite{singh2021diagonal, johnston2019pairwise} (see also \cite{nechita2021graphical}), due to their nice symmetry properties and their elegant parametrization by matrix triples. This class contains the depolarizing maps, the Schur multipliers, the classical maps and the Choi-type maps, as well as their mixtures \cite{singh2021diagonal,singh2022ppt}. Moreover, the entanglement breaking property of a DOC map is equivalent to its triple of matrices being \emph{triplewise completely positive} (TCP) \cite{singh2021diagonal}; this notion generalizes the completely positive matrices \cite{berman2003completely} and the pairwise completely positive matrices of \cite{johnston2019pairwise}. It was shown in \cite{singh2022ppt} that the PPT squared conjecture holds for all linear maps that are diagonal unitary covariant (DUC), a stronger condition than DOC. The same idea was extended in \cite{nechita2025random} to show that the composition of a PPT DUC map and a PPT DOC map is also entanglement breaking.

Another related line of research is concerned with the entanglement breaking (EB) index of a linear map $\Phi:\M{d}\to\M{d}$: the smallest number $n$ of iterations for which $\Phi^n$ is entanglement breaking \cite{Lami2015entanglebreak}. It was shown in \cite{Christandl2018} that the PPT squared conjecture is equivalent to the statement that every PPT map, in \emph{any} dimension, has EB index at most $2$. For unital or trace-preserving PPT maps, the iterates were shown to approach the cone of entanglement breaking maps \cite{kennedy2018composition}, and the EB index was shown to be finite for unital \cite{Rahaman2018} and for faithful \cite{hanson2020eventually} PPT channels. Recently, it was shown that \emph{every} PPT map has a finite entanglement breaking index \cite{park2026every}, and improved to a linear bound $2(d-1)$ for all PPT maps on $\M{d}$ \cite{turturean2026ppt}. This bound was later improved to $2d-3$ for $d\ge3$ \cite{henry2026uniform}, and to $d-1$ for channels whose Choi matrix is invariant under both partial transpositions \cite{henry2026slope}. The bound $2d-3$ is not tight for $d=3$, where the index is at most $2$ \cite{Christandl2018,Chen2019}. Some growth with $d$ is nevertheless unavoidable: for every $k$ there is a constant $C_k$ such that for every $d\ge C_k$ there is a unital PPT channel on $\M d$ with EB index exactly $k+1$ \cite{correia2026pptk}. Hence the largest EB index of a PPT map on $\M d$ tends to infinity with $d$, although the construction of \cite{correia2026pptk} does not give an explicit rate.
In this article, we show that the EB index of every PPT DOC map is at most $3$, in every dimension, in contrast with the general case just described.
For compositions of possibly different PPT DOC maps, three factors are needed \cite{gulati2026high}. Since that counterexample uses two different maps, whether the bound $3$ on the EB index is attained, i.e., whether $\Phi^2$ can fail to be entanglement breaking for a single PPT DOC map $\Phi$, remains open.

\subsection{Overview of the results}

The notion of factor width and its generalizations are central to our results. Factor width was introduced in \cite{Boman2005factor} for positive semidefinite matrices, and measures the size of the supports in a PSD decomposition in a fixed basis: a positive semidefinite matrix has factor width at most $k$ if it is a sum of positive semidefinite matrices, each of which is supported on at most $k$ coordinates. The factor width $2$ case also has a characterization in terms of the positive semidefiniteness of the so-called comparison matrix \cite[Theorem 9]{Boman2005factor}. The article \cite{singh2022ppt} extends this notion to TCP triples, and shows that any composition of two PPT DUC maps has a factor width $2$ decomposition.

Our contribution in this article is threefold:

\begin{enumerate}
    \item We study the cones of TCP triples of factor width $k$, and their analogues for the dual notion of triplewise copositive (TCOP) triples; the TCOP triples parametrize the DOC maps that are positive. We focus mainly on the factor width $2$ versions of both, and introduce the new classes of DOC linear maps corresponding to these cones. We call these maps \emph{width-$2$ EB} and \emph{width-$2$ positive}; they are sums of qubit EB maps, respectively of qubit positive maps, each acting on a pair of coordinates. The dual cones consist of the DOC maps whose restriction to every pair of coordinates is positive, respectively entanglement breaking; we call these maps \emph{$2$-local positive} and \emph{$2$-local EB}. We characterize the two width-$2$ classes by the positive semidefiniteness of a comparison matrix built from the triple, and the two $2$-local classes by entrywise inequalities.

    \item We study the composition properties of these DOC maps. We show that a PPT map sandwiched between two $2$-local EB maps is width-$2$ entanglement breaking, and that the composition of any four $2$-local EB maps is width-$2$ entanglement breaking:
    \begin{equation}\label{eq:intro-inclusions}
     \LocEB_d\circ\PPT_d\circ\LocEB_d\subseteq\WEB_d
     \qquad\text{and}\qquad
     (\LocEB_d)\cpow{4}\subseteq\WEB_d .
    \end{equation}%
    The first inclusion implies that PPT cubed is EB for DOC maps, since the $2$-local EB maps include the PPT maps. Both statements are optimal for $d\geq3$: there is a $2$-local EB map whose cube is not even completely positive, and the composition of two PPT DOC maps need not be width-$2$ EB (nor, for $d\ge22\,950$, entanglement breaking \cite{gulati2026high}).

    \item Finally, we show that compositions of \emph{two} PPT DOC maps have unbounded factor width: for every $k$, there is a dimension $d$ and there exist two PPT DOC maps on $\M{d}$ whose composition is entanglement breaking, but is not a sum of entanglement breaking DOC maps that each act on at most $k$ coordinates. The examples are built from regular graphs of large girth, and the width they require grows at least like $\log d/\log\log d$; an explicit example in dimension $56$, built from the Gewirtz graph, already excludes width $3$.
They show that decompositions of bounded width, which settle the case of three maps, cannot describe all entanglement breaking compositions of two. The obstruction is a matrix that is positive semidefinite on all small principal submatrices and pairs negatively with the coherence matrix of the composition; the counterexample of \cite{gulati2026high} starts from witnesses of this kind and chooses the populations so that they exclude decompositions of low Schmidt rank, not only of small coordinate support.
\end{enumerate}

\subsection{Organization}
The paper is organized as follows. \Cref{sec:preliminaries} establishes the notation and the preliminaries about linear maps, particularly the diagonal orthogonal covariant maps. \Cref{sec:factor-width} introduces the notion of factor width and the new classes of DOC linear maps.
\Cref{sec:three,sec:obstructions} contain the main results of this article: the composition theorems for DOC maps, and the obstructions to bounded width. \Cref{sec:questions} presents the conclusion and some open questions.

\section{Preliminaries}\label{sec:preliminaries}
\subsection{Notation}
We start by defining the notation used throughout this paper. A vector $v$ is an element in either $\C^n$ or $\R^n$. We sometimes also use Dirac's \emph{bra-ket} notation to write vectors. In this notation, column vectors $v \in \C^n$ are written as kets $\ket{v}$ and their dual row vectors (conjugate transposes) $v^* \in (\C^n)^*$ are written as bras $\bra{v}$. The standard \emph{inner product} $v^*w$ on $\C^n$ is denoted by $\braket{v}{w}$ and the rank-one matrix $vw^*$ is denoted by the \emph{outer product} $\ketbra{v}{w}$. The standard basis in $\C^n$ is denoted by $\{ \ket{i}\}_{i\in [n]}$, where $[n]:= \{1,2,\ldots ,n \}$.

We define $\M{n}$ as the set of \(n \times n\) complex matrices and $\Msa{n}:= \{A\in \M{n} : A=A^* \}$ as the set of $n\times n$ self-adjoint complex matrices, where the conjugate transpose of $A\in \M{n}$ is denoted by $A^*$. $\Mreal{n}$ and $\Mrealsa{n}$ are defined similarly for real matrices. The cone of positive semidefinite (PSD) matrices in $\M{n}$ is denoted by $\PSDC_n$, while the cone of real positive semidefinite matrices in $\Mreal{n}$ is denoted by $\PSDR_n$. The cone of entrywise nonnegative matrices is denoted by $\EWP_{n}$. For diagonals we use the following notation:
\begin{itemize}
    \item For a matrix $A \in \M{n}$, $\diag A \in \C^n$ denotes the vector containing the diagonal entries of $A$.
    \item For a vector $a \in \C^n$, $\Diag(a) \in \M{n}$ denotes the diagonal matrix with the entries of $a$ on the diagonal.
    \item For a matrix $A \in \M{n}$, $\dg{A}:=\Diag(\diag A)$ denotes the diagonal part of $A$, obtained by setting the off-diagonal entries of $A$ to zero. In other words, $\dg{\cdot}$ is the conditional expectation from $n \times n$ matrices onto the diagonal matrices.
\end{itemize}

We use ${I}_n$ to denote the identity matrix, and ${J}_n$ to denote the matrix with all entries equal to $1$. We define the vector of all ones as $\ket{\one_n} := \sum^n_{i=1} \ket{i}$, so that $\ketbra{\one_n}{\one_n} = {J}_n$; we drop the subscript and write $\ket{\one}$ when the dimension is clear from the context. Finally, we introduce a specific notation that will be used frequently throughout this paper: \emph{the removal of the diagonal part} of a matrix, denoted by
    $$\off{A}:=A-\dg{A}=\sum_{i\neq j}A_{ij}\ketbra{i}{j}, \quad A\in \M{n}.$$
We shall use the $\emb$ notation to denote embeddings of two different things:
\begin{itemize}
    \item For a matrix $A \in \M{k}$ and $I \subseteq [n]$ such that $|I| = k$, $\emb_I(A) \in \M{n}$ denotes the matrix that embeds $A$ into the indices $I$ of the matrix of size $n$. 
    \item For a matrix triple $(A,B,C) \in \M{k}^{\times 3}$ and $I \subseteq [n]$ such that $|I| = k$, $$\emb_I((A,B,C)) := (\emb_I(A),\emb_I(B),\emb_I(C)) \in \M{n}^{\times 3}.$$
\end{itemize}
Similarly, we use the notation $\restr{\,\cdot\,}{I}$ to denote restrictions:
\begin{itemize}
    \item For a matrix $A \in \M{n}$ and $I \subseteq [n]$ such that $|I| = k$, $\restr{A}{I} \in \M{k}$ denotes the principal submatrix of $A$ with rows and columns in $I$.
    \item For a matrix triple $(A,B,C) \in \M{n}^{\times 3}$ and $I \subseteq [n]$ such that $|I| = k$, $$\restr{(A,B,C)}{I} := (\restr{A}{I},\restr{B}{I},\restr{C}{I}) \in \M{k}^{\times 3}.$$
\end{itemize}
In particular, $\restr{\emb_I(A)}{I}=A$ for every $A\in\M{k}$.

\subsection{Cones of linear maps}
In this section, we provide background on the properties of linear maps that play a significant role in entanglement theory.

\begin{definition}

We define the following notions for linear maps:
\begin{enumerate}
\item A linear map $\Phi:\M{n}\to\M{n}$ is called \textit{positive} if $\Phi(X) \in \PSDC_{n}$ for all $X \in \PSDC_{n}$.

\item A linear map $\Phi:\M{n}\to\M{n}$ is \textit{\(k\)-positive} if the map $\id_{k} \otimes \Phi : \M{k} \otimes \M{n} \to \M{k}\otimes \M{n}$ is positive, where $\id_{k}:\M{k}\to \M{k}$ is the identity map.
\end{enumerate}
\end{definition}

A positive map is trivially $1$-positive.

\begin{definition}
Let $\trans$ be the transposition map. We define the following properties of linear maps:
\begin{enumerate}
    \item A linear map $\Phi:\M{n}\to\M{n}$ is completely positive if it is $k$-positive for all $k \geq 1$.
    \item A linear map $\Phi:\M{n}\to\M{n}$ is called \textit{completely copositive} if $\Phi\circ \trans$ is completely positive, or equivalently, $\Phi = \Psi\circ \trans$ where $\Psi$ is completely positive.
    \item A linear map $\Phi:\M{n}\to\M{n}$ is called \textit{PPT}  if it is completely positive and completely copositive.
    \item  A completely positive linear map $\Phi:\M{n}\to\M{n}$ is entanglement breaking if $(\Phi \otimes \id_n) (X)$ is separable for all positive semidefinite $X \in \M{n}\otimes\M{n}$.
\end{enumerate}
\end{definition}

A linear map $\Phi:\M{n}\to\M{n}$ that is $n$-positive is completely positive. Positive maps, completely positive maps, and PPT maps are closed under composition, while the completely copositive maps are not.

\begin{definition}
    A linear map $\Phi:\M{n}\to\M{n}$ is said to be decomposable if it is a sum of a completely positive map and a completely copositive map, i.e.,
    $\Phi = \Phi_1 + \Phi_2\circ \trans$ where $\Phi_1, \Phi_2$ are completely positive.
\end{definition}

Paradigmatic examples of decomposable maps are the identity map $\id$, the transposition map $\trans$, and the depolarizing map $\rho\mapsto\Tr(\rho)I_n$, together with their convex sums. The convex properties of linear maps have a dual connection to the convex properties of bipartite matrices. We provide these well-known duality conditions in the next theorem \cite{horodecki1996separability,kye2023compositions}.

\begin{theorem}
\label{thm:duality-of-bipartite-states}
    The following duality conditions are true for bipartite quantum states $\rho \in \M{n} \otimes \M{n}$ and linear maps $\M{n}\to\M{n}$.

    \begin{itemize}
        \item $\rho$ is positive semidefinite if and only if
        $(\Phi \otimes \id_n)(\rho) \succeq 0$ for all completely positive maps $\Phi:\M{n}\to\M{n}$.
        \item $\rho$ is PPT if and only if $(\Phi \otimes \id_n)(\rho) \succeq 0$ for all decomposable maps $\Phi:\M{n}\to\M{n}$.
        \item $\rho$ is separable if and only if $(\Phi \otimes \id_n)(\rho) \succeq 0$ for all positive maps $\Phi:\M{n}\to\M{n}$.
    \end{itemize}
\end{theorem}

\begin{remark}
    Decomposability of a linear map implies its positivity, and conversely, all positive maps $\M{2}\to\M{2}$, i.e., those on a qubit, are decomposable. On the dual side, by \cref{thm:duality-of-bipartite-states}, this implies that all $2\otimes 2$ PPT states are separable.
\end{remark} The convex properties of linear maps can also be understood in terms of matrix properties through the Choi--Jamio{\l}kowski isomorphism, which provides a bijection between linear maps on matrix algebras and bipartite matrices.

\begin{lemma}[Choi--Jamio{\l}kowski isomorphism \cite{choi1975completely}]  \label{lemma:CJiso}
Define the linear bijection $J$ from the linear maps $\M{d}\to\M{d}$ to $\M{d} \otimes \M{d}$ by the (output-first) convention
\begin{equation}\label{eq:choi-convention}
 \Choi{\Phi} = \sum_{i,j=1}^d \Phi(\ketbra{i}{j}) \otimes \ketbra{i}{j}.
\end{equation}
Then a linear map $\Phi:\M{d}\to\M{d}$ is
\begin{enumerate}
    \item Hermiticity preserving if and only if $\Choi{\Phi}$ is self-adjoint,
    \item positive if and only if $\Choi{\Phi}$ is block positive, i.e., $\bra{x \otimes y} \Choi{\Phi} \ket{x \otimes y} \geq 0$ for all $\ket{x}, \ket{y} \in \C^d$,
    \item completely positive if and only if $\Choi{\Phi}$ is positive semidefinite,
    \item completely copositive if and only if $\Choi{\Phi}^\ptrans$ is positive semidefinite,
    \item decomposable if and only if there exist $X_1, X_2 \succeq 0$ such that $\Choi{\Phi} = X_1 + X_2^\ptrans$,
    \item entanglement breaking if and only if $\Choi{\Phi}$ is separable.
\end{enumerate}
\end{lemma}
In \cref{lemma:CJiso}, part~$(5)$ appears in \cite{stormer1982}, while part~$(6)$ is due to \cite{horodecki2003entanglement}. Cones of linear maps $\M d\to\M d$ are written in calligraphic letters: $\POS$, $\DEC$, $\PPT$, $\EB$, $\CP$ and $\coCP$ denote the cones of positive, decomposable, PPT, entanglement-breaking, completely positive and completely copositive linear maps, respectively.

\subsection{Diagonal orthogonal covariant maps}

We provide some background about the class of quantum maps and matrices that play an important role in this paper, because of their nice symmetry properties. These maps, together with the corresponding local diagonal orthogonal invariant (LDOI) bipartite matrices, were introduced in \cite{nechita2021graphical,singh2021diagonal}; they contain the (conjugate) local diagonal unitary invariant families studied in \cite{johnston2019pairwise,singh2021diagonal}. We refer to \cite{singh2021diagonal} for a detailed account. Let $\DOgrp_n\subseteq \mathcal{U}_n$ denote the group of diagonal orthogonal matrices, i.e., the group of matrices with signs $\pm 1$ on the diagonal.

\begin{definition}\label[definition]{def:doc}
A map is \emph{diagonal orthogonal covariant} (DOC) if
\[
 \Phi(\Deps X \Deps)
 =\Deps\Phi(X)\Deps,
 \qquad \Deps=\Diag(\varepsilon_1,\ldots,\varepsilon_d),
 \quad \varepsilon_i\in\{\pm1\}.
\]
The real vector space of Hermiticity-preserving DOC maps is denoted by
$\V_d$. 
\end{definition}

For a linear map $\Phi:\M d\to\M d$ and a sign matrix $\Deps$, write $\Phi^\varepsilon(X)=\Deps\Phi(\Deps X\Deps)\Deps$, and define the twirl of $\Phi$ by
\[
 \twirl(\Phi):=2^{-d}\sum_{\varepsilon}\Phi^\varepsilon ,
\]
so that $\Choi{\twirl(\Phi)}=\twirl(\Choi{\Phi})$, where on the right $\twirl(Z):=2^{-d}\sum_{\varepsilon}(\Deps\otimes\Deps)Z(\Deps\otimes\Deps)$ for $Z\in\M d\otimes\M d$; this holds since $\Choi{\Phi^\varepsilon}=(\Deps\otimes\Deps)\Choi{\Phi}(\Deps\otimes\Deps)$. In particular $\twirl(\Phi)$ is DOC, $\twirl(\Phi)=\Phi$ for DOC maps $\Phi$, and $\twirl$ preserves positivity, complete positivity, and the entanglement-breaking property. For $n\le d$ we write $\twirl_n$, or $\twirl_S$ when $n=|S|$, for the same twirl on maps $\M n\to\M n$.

The DOC maps can be parametrized by matrix triples $(A,B,C)$ that satisfy $\diag A=\diag B=\diag C$ in the following fashion \cite{singh2021diagonal}:

\begin{equation}\label{eq:doc}
 \PhiT{A,B,C}(X)=\Diag(A\diag X)+\off{B}\odot X
                                  +\off{C}\odot X^{\trans}.
\end{equation} For Hermiticity-preserving maps, the triple additionally satisfies the properties: $A\in\Mreal{d}$,
$B=B^*$, $C=C^*.$ Writing $\ChoiT{A,B,C}:=\Choi{\PhiT{A,B,C}}$, direct substitution gives
\begin{equation}\label{eq:choi}
 \ChoiT{A,B,C}=\sum_{i,j}A_{ij}\proj{ij}
       +\sum_{i\ne j}B_{ij}\ket{ii}\bra{jj}
       +\sum_{i\ne j}C_{ij}\ket{ij}\bra{ji}.
\end{equation}
Thus the common diagonal appears only in the first sum. The matrix is
the orthogonal direct sum of $B$ (on $\Span\{\ket{ii}\}$)
and the blocks
\[
 \begin{pmatrix}A_{ij}&C_{ij}\\\overline{C_{ij}}&A_{ji}\end{pmatrix},
 \qquad i<j.
\]
Moreover, $\ChoiT{A,B,C}^\ptrans=\ChoiT{A,C,B}.$ We recall the conditions on the triple for which the DOC map lies in the different convex cones of linear maps.

\begin{proposition}[\cite{singh2021diagonal}]\label[proposition]{prop:ppt}
For a Hermiticity-preserving DOC triple with common diagonal $a$,
\begin{align}
 \PhiT{A,B,C}\in\CP
 &\iff A\ge0,\quad B\succeq0,\quad
          A_{ij}A_{ji}\ge|C_{ij}|^2\quad(i\ne j),\label{eq:cp}\\
 \PhiT{A,B,C}\in\PPT
 &\iff A\ge0,\quad B,C\succeq0,\quad
          A_{ij}A_{ji}\ge\max\{|B_{ij}|^2,|C_{ij}|^2\}\quad(i\ne j).
 \label{eq:ppt}
\end{align}
\end{proposition}

\bigskip
\noindent \emph{Classical maps.} If a DOC map has no coherence terms (i.e., both $B$ and $C$ are diagonal), then we call it a classical map. For $Q\in\Mreal{d}$ we write
\begin{equation}\label{eq:classical}
 \Cl{Q}:=\PhiT{Q,\dg{Q},\dg{Q}},\qquad
 \text{i.e.}\qquad \Cl{Q}(X)=\Diag(Q\diag X)
 =\sum_{k,l}Q_{kl}X_{ll}\proj k .
\end{equation}

For instance, for
$\delta\in\R^d$, $\Cl{\Diag(\delta)}(X)=\Diag(\delta\odot\diag X)$
multiplies the diagonal entries of $X$ by $\delta$ and deletes all
off-diagonal ones. If $Q\ge0$, then $\Cl{Q}$ is a conic combination of
the measure-and-prepare maps $X\mapsto X_{ll}\proj k$, and hence it is
entanglement breaking, and in particular positive and PPT.

\bigskip
\noindent The composition of two DOC maps is again DOC \cite{singh2021diagonal,singh2022ppt}. If $\PhiT{A,B,C}\circ\PhiT{A',B',C'}
=\PhiT{P,U,V}$, then
\begin{equation}\label{eq:composition}
 \begin{aligned}
 P&=AA',&\diag U&=\diag V=\diag P,\\
 U_{ij}&=B_{ij}B'_{ij}+C_{ij}\overline{C'_{ij}},&
 V_{ij}&=B_{ij}C'_{ij}+C_{ij}\overline{B'_{ij}}\quad(i\ne j).
 \end{aligned}
\end{equation}

Cones of linear maps are always written in calligraphic letters. For such a cone $\mathcal K$ of maps $\M d\to\M d$, we write $\mathcal K_d:=\mathcal K\cap\V_d$ for the cone of its Hermiticity-preserving DOC maps (see \cref{def:doc}); for example, $\CP_d$, $\PPT_d$, $\EB_d$, $\DEC_d$ and $\POS_d$ are the cones of completely positive, PPT, entanglement-breaking, decomposable and positive DOC maps on $\M d$. Cones of matrix triples, such as the cones $\TCP_d$ and $\TCOP_d$ below, are written in sans-serif letters.

We briefly describe the convex cone of triplewise completely positive matrices, which was introduced in \cite{singh2021diagonal} as a generalization of the well-studied cone of completely positive (CP) matrices \cite{berman2003completely}, and of the pairwise completely positive (PCP) matrices of \cite{johnston2019pairwise}, to matrix triples.

\begin{definition}\label[definition]{def:tcp}
For $x,y\in\C^d$, define the TCP atom
\begin{equation}\label{eq:atom}
 \atom xy=
 \left(\ketbra{x \odot \overline{x}}{y \odot \overline{y}}, \ketbra{x\odot y}{x \odot y}, \ketbra{x\odot\overline y}{x\odot\overline y}\right).
\end{equation}
A triple is \emph{triplewise completely positive} (TCP) if it is a
finite conic sum of such atoms. 
\end{definition}

Finally, we recall the following result from \cite{singh2021diagonal} showing the correspondence between the TCP property of triples and the EB property of DOC maps.

\begin{proposition}\label[proposition]{prop:tcp-eb}
A DOC map is entanglement breaking if and only if its triple is TCP.
\end{proposition}

Dually, in analogy with the cone of pairwise copositive (PCOP) matrices of \cite{gulati2025positive}, we define the cone of triplewise copositive matrices.

\begin{definition}\label[definition]{def:tcop}
A Hermiticity-preserving DOC triple $(A,B,C)$ is \emph{triplewise copositive} (TCOP) if
\begin{equation}\label{eq:tcop}
 \bra{x\odot\overline x}A\ket{y\odot\overline y}
 +\bra{x\odot y}\off{B}\ket{x\odot y}
 +\bra{x\odot\overline y}\off{C}\ket{x\odot\overline y}\ \ge\ 0
 \qquad\text{for all } x,y\in\C^d .
\end{equation}
The set of such triples is denoted by $\TCOP_d$.
\end{definition}

The three vectors appearing in \eqref{eq:tcop} are those of the TCP atom $\atom xy$ of \eqref{eq:atom}; therefore, it can be deduced that $\TCOP_d$ is the dual cone of $\TCP_d$. The following result is the triple analogue of \cite[Proposition 3.4]{gulati2025positive}.

\begin{proposition}\label[proposition]{prop:tcop-pos}
A DOC map $\PhiT{A,B,C}$ is positive if and only if $(A,B,C)\in\TCOP_d$.
\end{proposition}
\begin{proof}
The map is positive if and only if its Choi matrix is block positive. For $x,y\in\C^d$, using \eqref{eq:choi} and $\braket{x\otimes y}{ij}=\overline{x_i}\,\overline{y_j}$,
\begin{align*}
 \bra{x\otimes y}\ChoiT{A,B,C}\ket{x\otimes y}
 &=\sum_{i,j}A_{ij}|x_i|^2|y_j|^2
   +\sum_{i\ne j}B_{ij}\,\overline{x_iy_i}\,x_jy_j
   +\sum_{i\ne j}C_{ij}\,\overline{x_i}y_i\,x_j\overline{y_j}\\
 &=\bra{x\odot\overline x}A\ket{y\odot\overline y}
 +\bra{x\odot y}\off{B}\ket{x\odot y}
 +\bra{x\odot\overline y}\off{C}\ket{x\odot\overline y},
\end{align*}
which is the left-hand side of \eqref{eq:tcop}.
\end{proof}

Recall that a map $\M2\to\M2$ is entanglement breaking if and only if it is PPT \cite{horodecki1996separability}, and positive if and only if it is decomposable \cite{stormer1963positive,woronowicz1976positive}. For qubit DOC maps, the cones $\TCP_2$ and $\TCOP_2$ are described by explicit inequalities. 

\begin{proposition}[\cite{singh2021diagonal}]\label{prop:qubit}
    Let $\PhiT{A,B,C} : \M{2} \to \M{2}$ be a Hermiticity-preserving qubit DOC map, that is, $A_{ij} \in \R$ for all $i,j \in \{1,2\}$, $B_{12} =\overline{B_{21}}$ and $C_{12} =\overline{C_{21}}$. Then:

    \begin{enumerate}[label=(\roman*)]
        \item\label{it:qubit-ppt} $\PhiT{A,B,C}$ is PPT iff EB iff
        \[
         A_{ij}\ge0\quad(i,j\in\{1,2\}),\qquad
         A_{11}A_{22}\ge\max\{|B_{12}|^2,|C_{12}|^2\},\qquad
         A_{12}A_{21}\ge\max\{|B_{12}|^2,|C_{12}|^2\};
        \]

        \item\label{it:qubit-pos} $\PhiT{A,B,C}$ is positive iff decomposable iff
        \[
         A_{ij}\ge0\quad(i,j\in\{1,2\}),\qquad
         |B_{12}|+|C_{12}|\le\sqrt{A_{11}A_{22}}+\sqrt{A_{12}A_{21}}.
        \]
    \end{enumerate}
\end{proposition}
 
\section{Factor widths and dualities}\label{sec:factor-width}
In this section, we collect some results about the \emph{factor width} of matrix cones; this measures the minimum support needed in the different decompositions of the matrices (or triples). Such a concept was in use for completely positive matrices \cite{berman2003completely}, although it was not called as such. For positive semidefinite matrices, it was first analysed in \cite{Boman2005factor}. The concept of factor width was also generalized to TCP triples in \cite{singh2022ppt}. We prove a new characterization of TCP triples of width $2$ in terms of the positivity of a comparison matrix, and this complements and generalizes similar results about CP, PSD, and PCP cones \cite{berman2003completely,Boman2005factor,singh2022ppt}. We also define the width-$k$ version of the triplewise copositive (TCOP) cone, the dual of the TCP cone. The TCOP cone of width $2$ is likewise characterized by the positivity of a different comparison matrix. Finally, we describe the dual cones; we also show that these are described by \emph{local} entrywise positivity conditions on the matrices (or triples).

\subsection{PSD matrices of factor width $k$}

The cone $\PSD_d^k$ of PSD matrices of factor width $k$
consists of the Hermitian matrices of the form $\sum_\alpha \proj{z_\alpha}$
with $|\supp{z_\alpha}|\le k$ for all $\alpha$. Let
$$
 \LocPSD_d^k:=\bigl\{W\in\Msa d:\ \restr{W}{I}\succeq0
 \text{ for every } I\subseteq[d] \text{ with } |I|\le k\bigr\}
$$
be the cone of \emph{$k$-locally positive semidefinite matrices} \cite{blekherman2022hyperbolic}. These are the Hermitian matrices all of whose principal submatrices of
size at most $k$ are PSD. For a cone $\mathcal K\subseteq\Msa d$, write
$$
 \mathcal K\dual:=\bigl\{W\in\Msa d:\ \Tr(WZ)\ge0\ \text{ for all } Z\in\mathcal K\bigr\}
$$
for its dual cone with respect to the trace pairing $\langle W,Z\rangle=\Tr(WZ)$. We have the following duality result, which can be easily deduced from the definitions; we leave the proof to the reader.

\begin{lemma}\label[lemma]{lem:locpsd-dual}
For $1\le k\le d$, the closed convex cones $\PSD_d^k$ and $\LocPSD_d^k$ are dual to
each other:
$$
 (\PSD_d^k)\dual=\LocPSD_d^k
 \qquad\text{and}\qquad
 (\LocPSD_d^k)\dual=\PSD_d^k.
$$
\end{lemma}

In particular, a matrix $Z\in\Msa{d}$ does not belong to $\PSD_d^k$ if
and only if some $W\in\LocPSD_d^k$ satisfies $\Tr(WZ)<0$; such a $W$
serves as a witness of factor width larger than $k$. 

We now recall the result from \cite{Boman2005factor} that characterizes $\PSD_d^2$ in terms of the comparison matrix; for any matrix $P \in \M{d}$, the comparison matrix is defined as

\[
 \Cmp{P}_{ij} :=
 \begin{cases}
  \phantom{-}|P_{ii}|, & i=j,\\
  -|P_{ij}|, & i\neq j,
 \end{cases}
\]
that is, $\Cmp{P}=2\Diag(|P_{11}|,\ldots,|P_{dd}|)-|P|$ with $|P|$ the entrywise modulus. In addition to the comparison matrix, we give an alternative characterization in terms of a system of constraints on the entries.

\begin{lemma}[see also {\cite[Theorem 9]{Boman2005factor}}]\label{lem:allocation}
Let $H\in\Msa{d}$ have nonnegative diagonal. The following are equivalent.
\begin{enumerate}[label=(\roman*)]
 \item\label{it:alloc-i} $H\in\PSD_d^2$;
 \item\label{it:alloc-ii} the comparison matrix satisfies $\Cmp{H}\succeq0$;
 \item\label{it:alloc-iii} there are $f_{ij}\ge0$ $(i\neq j)$ with
\[
 \sum_{j\neq i}f_{ij}\le H_{ii},\qquad f_{ij}f_{ji}\ge |H_{ij}|^2 .
\] 
\end{enumerate}

Moreover, the $f_{ij}$ in \ref{it:alloc-iii} can always be chosen with $f_{ij}f_{ji}=|H_{ij}|^2$, and each of these conditions implies $H\succeq0$.
\end{lemma}
\begin{proof}

By \cite[Theorem 9]{Boman2005factor} and \cite[Theorem~3.9]{singh2022ppt}, we have \ref{it:alloc-i}$\Leftrightarrow$\ref{it:alloc-ii}. We show the equivalence \ref{it:alloc-iii}$\Leftrightarrow$\ref{it:alloc-i}.

($\implies$) Set $\delta_i=H_{ii}-\sum_{j\ne i}f_{ij}\ge0$. Comparing entries,
\begin{equation}\label{eq:comparison-sum}
 H=\Diag(\delta)+\sum_{i<j}\emb_{\{i,j\}}\begin{pmatrix}f_{ij}&H_{ij}\\H_{ji}&f_{ji}\end{pmatrix}.
\end{equation}
Each $2\times2$ block has nonnegative diagonal and determinant $f_{ij}f_{ji}-|H_{ij}|^2\ge0$, hence $H \in \PSD^2_d$.

\smallskip
($\impliedby$) $H=\sum_\alpha \ket{v_\alpha} \bra{v_\alpha}$ with $|\supp{v_\alpha}|\le2$ for every $\alpha$. Grouping the summands by their support, the terms with $\supp{v_\alpha}=\{i\}$ add up to $h_i\proj{i}$ for some $h_i\ge0$, and for each pair $i<j$ the terms with $\supp{v_\alpha}=\{i,j\}$ add up to $\emb_{\{i,j\}}(Q^{ij})$ for some positive semidefinite $Q^{ij}\in\M{2}$. Hence
\[
 H=\Diag(h)+\sum_{i<j}\emb_{\{i,j\}}(Q^{ij}).
\]
For $i<j$ we now define $f_{ij}$ using the diagonal entries of the blocks,
\[
 f_{ij}:=Q^{ij}_{11},\qquad f_{ji}:=Q^{ij}_{22}.
\]
Since $Q^{ij}\succeq0$, we have $f_{ij},f_{ji}\ge0$ and $f_{ij}f_{ji}\ge|Q^{ij}_{12}|^2$. Comparing diagonal entries gives $H_{ii}=h_i+\sum_{j\ne i}f_{ij}$, so $\sum_{j\ne i}f_{ij}=H_{ii}-h_i\le H_{ii}$. Off the diagonal, only the block $Q^{ij}$ contributes to position $(i,j)$, so $Q^{ij}_{12}=H_{ij}$, and therefore $f_{ij}f_{ji}\ge|H_{ij}|^2$.

\smallskip
\noindent For the final assertion, let $f_{ij}$ be as in \ref{it:alloc-iii}. If $H_{ij}=0$, replace $f_{ij}$ and $f_{ji}$ by $0$. Otherwise $f_{ij}f_{ji}\ge|H_{ij}|^2>0$, and we replace $f_{ij}$ by $f_{ij}\,|H_{ij}|^2/(f_{ij}f_{ji})\le f_{ij}$, keeping $f_{ji}$. In both cases the new values satisfy $f_{ij}f_{ji}=|H_{ij}|^2$, and since no $f_{ij}$ increased, the row constraints $\sum_{j\ne i}f_{ij}\le H_{ii}$ still hold.
\end{proof}

\subsection{TCP and TCOP matrices of factor width $k$}

For $1\le k\le d$, the cone $\TCP_d^k$ consists of the triples that are finite conic sums of TCP atoms $\atom xy$ (see \eqref{eq:atom}) whose joint support satisfies $|\supp{x}\cup\supp{y}|\le k$ for every atom in the decomposition. Clearly, we have the inclusion $\TCP_d^k \subseteq \TCP^{k+1}_d$ and the equality $\TCP^{d}_d = \TCP_d.$ Moreover, the first level is $\TCP^{1}_d = \{(\Diag(a), \Diag(a), \Diag(a)) \mid a \in \mathbb{R}^d_+\}.$

\begin{remark}\label[remark]{rem:coherence-width}
Our definition of $\TCP^{k}_d$ differs slightly from the one in \cite{singh2022ppt}, which bounds the intersection of the supports, $|\supp{x\odot y}|=|\supp{x}\cap\supp{y}|\le k$, instead of the union. Since $|\supp{x}\cup\supp{y}|\le k$ implies $|\supp{x\odot y}|\le k$, our definition is a priori more restrictive. However, the two definitions agree for every $k\ge2$.

To see this, let $\atom xy$ be an atom with $S:=\supp{x}\cap\supp{y}$ of size at most $k$, and let $x',y'$ be the restrictions of $x,y$ to $S$, extended by zero. The atom $\atom{x'}{y'}$ has the same second and third matrices as $\atom xy$, and its first matrix is the first matrix $A=\ketbra{x\odot\overline x}{y\odot\overline y}$ of $\atom xy$ restricted to $S\times S$. The remaining entries $A_{ij}=|x_i|^2|y_j|^2$ with $(i,j)\notin S\times S$ have $i\ne j$, since $A_{ii}\ne0$ forces $i\in S$. Hence
\[
 \atom xy=\atom{x'}{y'}+\sum_{(i,j)\notin S\times S}\atom{\sqrt{A_{ij}}\,\ket{i}}{\ket{j}},
\]
where each atom $\atom{\sqrt{A_{ij}}\,\ket{i}}{\ket{j}}=(A_{ij}\ketbra ij,0,0)$ has joint support $\{i,j\}$ of size $2\le k$, and $|\supp{x'}\cup\supp{y'}|=|S|\le k$.
\end{remark}

The following proposition follows directly from the definition.
\begin{proposition}\label[proposition]{lem:local-sum}
Let $\emb_S$ embed a triple by zero outside $S\subseteq[d]$. Then
\begin{equation}\label{eq:local-sum}
 \TCP_d^k=
 \sum_{\substack{S\subseteq[d]\\1\le|S|\le k}}
       \emb_S(\TCP_{|S|}).
\end{equation}
\end{proposition}

We now prove that the width of the TCP decomposition of the triple $(A,B,C)$ implies the same width of the PSD decompositions of the matrices $B$ and $C.$ This provides a concrete test for the TCP width.

\begin{proposition}\label[proposition]{cor:fw-necessary}
Let $1\le k\le d$. If $(A,B,C)\in\TCP_d^k$, then $B,C\in\PSD_d^k$.
Consequently, if $(A,B,C)$ is a triple and some $W\in\LocPSD_d^k$
satisfies $\Tr(WB)<0$ or $\Tr(WC)<0$, then $(A,B,C)\notin\TCP_d^k$.
\end{proposition}
\begin{proof}
By definition, $(A,B,C)=\sum_\alpha \atom{x_\alpha}{y_\alpha}$ and $|\supp{x_\alpha}\cup\supp{y_\alpha}|\le k$ for
every $\alpha$. By \eqref{eq:atom}, the second and third slots are
$$
 B=\sum_\alpha \,\proj{x_\alpha\odot y_\alpha},
 \qquad
 C=\sum_\alpha \,\proj{x_\alpha\odot\overline{y_\alpha}}.
$$
Since $|\overline{y_i}|=|y_i|$ for every $i$, the vectors
$x_\alpha\odot y_\alpha$ and $x_\alpha\odot\overline{y_\alpha}$ have the
same support $\supp{x_\alpha}\cap\supp{y_\alpha}$, of size at most $k$. Now, both $B$ and $C$ are sums of rank-one matrices $\proj z$ with
$|\supp{z}|\le k$, that is, $B,C\in\PSD_d^k$.

For the second assertion, argue by contraposition: if
$(A,B,C)\in\TCP_d^k$, then $B,C\in\PSD_d^k$, and
\cref{lem:locpsd-dual} gives $\Tr(WB)\ge0$ and
$\Tr(WC)\ge0$ for every $W\in\LocPSD_d^k$.
\end{proof}

Similarly, we define the TCOP cone of factor width $k$ as the cone generated by TCOP triples supported on at most $k$ coordinates.

\begin{definition}\label[definition]{def:tcop-k}
For $1\le k\le d$, let
\[
 \TCOP_d^k:=
 \sum_{\substack{S\subseteq[d]\\1\le|S|\le k}}
       \emb_S(\TCOP_{|S|}),
\]
where $\emb_S$ embeds a triple by zero outside $S$.
\end{definition}

Clearly $\TCOP_d^k\subseteq\TCOP_d^{k+1}$ and $\TCOP_d^d=\TCOP_d.$ We also have the equality $\TCOP_d^1 =\TCP_d^1= {\{(\Diag(a), \Diag(a), \Diag(a)) \mid a \in \mathbb{R}^d_+\}}.$

\begin{remark}
    Note that $\TCOP_d^k$ is \emph{not} the dual cone of $\TCP_d^k$, except in the case $k=d$.
\end{remark}

In analogy with $\LocPSD_d^k$, we also define the local counterparts of these cones, obtained by imposing the TCP or TCOP condition only on the restrictions to at most $k$ coordinates.

\begin{definition}\label[definition]{def:loc-tcp}
For $1\le k\le d$, let
\begin{align*}
 \LocTCP_d^k&:=\bigl\{(A,B,C):\ \bigl(\restr{A}{S},\restr{B}{S},\restr{C}{S}\bigr)\in\TCP_{|S|}\ \text{ for every } S\subseteq[d] \text{ with } 1\le|S|\le k\bigr\},\\
 \LocTCOP_d^k&:=\bigl\{(A,B,C):\ \bigl(\restr{A}{S},\restr{B}{S},\restr{C}{S}\bigr)\in\TCOP_{|S|}\ \text{ for every } S\subseteq[d] \text{ with } 1\le|S|\le k\bigr\},
\end{align*}
where $(A,B,C)$ ranges over the Hermiticity-preserving DOC triples.
\end{definition} Clearly $\LocTCP_d^{k+1}\subseteq\LocTCP_d^k$ and $\LocTCOP_d^{k+1}\subseteq\LocTCOP_d^k$. Again, $\LocTCP_d^d=\TCP_d$ and $\LocTCOP_d^d=\TCOP_d$, since the restriction of a TCP (respectively TCOP) triple to a subset of coordinates is again TCP (respectively TCOP). For Hermiticity-preserving DOC triples $T=(A,B,C)$ and $T'=(A',B',C')$ we use the Hilbert--Schmidt pairing of their Choi matrices,
\begin{equation}\label{eq:pairing-triples}
 \pairJ{T}{T'}:=\Tr\bigl(\ChoiT{A,B,C}\,\ChoiT{A',B',C'}\bigr)
 =\sum_{i,j}A_{ij}A'_{ij}+\sum_{i\ne j}\overline{B_{ij}}\,B'_{ij}+\sum_{i\ne j}\overline{C_{ij}}\,C'_{ij},
\end{equation}
where the second expression follows from \eqref{eq:choi}, and the dual $\mathcal K\dual$ of a cone $\mathcal K$ of triples is taken with respect to this pairing. As for positive semidefinite matrices, the local cones are the duals of the factor-width cones. 

\begin{proposition}\label[proposition]{prop:tcp-duality}
For $1\le k\le d$,
\[
 (\TCP_d^k)\dual=\LocTCOP_d^k\qquad\text{and}\qquad(\TCOP_d^k)\dual=\LocTCP_d^k .
\]
In particular, $\TCP_d\dual=\TCOP_d$ and $\TCOP_d\dual=\TCP_d$.
\end{proposition}
\begin{proof}
We first show the last assertion. For $x,y\in\C^d$, inserting the atom \eqref{eq:atom} into \eqref{eq:pairing-triples} gives
\[
 \pairJ{(A,B,C)}{\atom xy}
 =\bra{x\odot\overline x}A\ket{y\odot\overline y}
 +\bra{x\odot y}\off{B}\ket{x\odot y}
 +\bra{x\odot\overline y}\off{C}\ket{x\odot\overline y},
\]
which is the left-hand side of \eqref{eq:tcop}. Since $\TCP_d$ is the conic hull of the atoms, a triple lies in $\TCP_d\dual$ if and only if \eqref{eq:tcop} holds for all $x,y$, that is, $\TCP_d\dual=\TCOP_d$. By \cref{prop:tcp-eb}, $\TCP_d$ is the cone of triples of the entanglement-breaking DOC maps; it is convex and closed, since the cone of separable matrices is closed. Hence $\TCOP_d\dual=(\TCP_d)\bidual=\TCP_d$ by the bipolar theorem.

Now let $S\subseteq[d]$ and let $T'$ be a triple on the coordinates $S$. Since $\emb_S(T')$ vanishes outside $S\times S$, \eqref{eq:pairing-triples} gives
\[
 \pairJ{T}{\emb_S(T')}=\pairJ{\restr{T}{S}}{T'},\qquad \restr{T}{S}:=\bigl(\restr{A}{S},\restr{B}{S},\restr{C}{S}\bigr).
\]
Consequently, for cones $\mathcal K_S$ of triples on the coordinates $S$, the dual of $\sum_S\emb_S(\mathcal K_S)$ consists of the triples $T$ with $\restr{T}{S}\in\mathcal K_S\dual$ for every $S$. Both $\TCP_d^k$ and $\TCOP_d^k$ are sums of this form. Applying the first part in dimension $|S|$ gives both identities.
\end{proof}

Analogously to \cref{lem:allocation} for PSD matrices of width $2$, we can show that the TCP cone of factor width $2$ also has a characterization in terms of the positivity of a matrix (now defined using the triple); this also generalizes \cite[Theorem 3.9]{singh2022ppt}. For a Hermiticity-preserving DOC triple $(A,B,C)$ with common diagonal $a$, define the matrix $N$ entrywise as 
\begin{equation}\label{eq:joint-N}
    N_{ij}:=\begin{cases}
        0, & i=j,\\
        \max\{|B_{ij}|,|C_{ij}|\}, & i\ne j.
    \end{cases}
\end{equation} Then, we can define the max-comparison matrix for a triple:
\begin{equation}\label{eq:comparison}
    \Cmp{A,B,C}:=\Diag(a)-N.
\end{equation}
This is a generalization of the comparison matrix in the following sense: if $B$ (respectively $C$) is diagonal, then $\Cmp{A,B,C}$ is the comparison matrix of $C$ (respectively $B$).
\smallskip

\begin{theorem}[See also \cite{singh2022ppt}]\label{thm:tcp2}
Let $(A,B,C)$ be a Hermiticity-preserving DOC triple with common diagonal $a$, and let $N$ be as in \eqref{eq:joint-N}. Then the following are equivalent:
\begin{enumerate}[label=(\roman*)]
 \item\label{it:tcp2-i} $(A,B,C)\in\TCP_d^2$;
 \item\label{it:tcp2-ii} $A\ge0$, $A_{ij}A_{ji}\ge N_{ij}^2$ for all $i\neq j$, and there are $f_{ij}\ge0$ with
 \begin{equation}\label{eq:allocations}
  \sum_{j\ne i}f_{ij}\le a_i,\qquad f_{ij}f_{ji}\ge N_{ij}^2;
 \end{equation}
 \item\label{it:tcp2-iii} $A\ge0$, $A_{ij}A_{ji}\ge N_{ij}^2$ for all $i\neq j$, and the max-comparison matrix $\Cmp{A,B,C}=\Diag(a)-N$ is positive semidefinite.
\end{enumerate}

\end{theorem}

\begin{proof}
The equivalence \ref{it:tcp2-ii}$\Leftrightarrow$\ref{it:tcp2-iii} can be directly deduced from \cref{lem:allocation}. We prove the remaining implications.

\smallskip
\noindent\ref{it:tcp2-i}$\Rightarrow$\ref{it:tcp2-ii}.
Since $(A,B,C) \in \TCP_d^2$, it has a decomposition $\sum_\alpha\atom{x_\alpha}{y_\alpha}$ with joint supports $|\supp{x_\alpha}\cup\supp{y_\alpha}|\le2$; moreover, the three matrices have the common diagonal given entrywise by $a_i:=\sum_\alpha |x_{\alpha,i}|^2 |y_{\alpha,i}|^2$. Define $w_\alpha:= \abs( x_\alpha\odot y_\alpha).$  
By the triangle inequality, $|B_{ij}|,|C_{ij}|\le\sum_\alpha w_{\alpha,i}w_{\alpha,j}$, and therefore $N_{ij}\le\sum_\alpha w_{\alpha,i}w_{\alpha,j}$. By Cauchy--Schwarz,
\[
 \begin{aligned}
 A_{ij}A_{ji}
 &=\Bigl(\sum_\alpha|x_{\alpha,i}|^2|y_{\alpha,j}|^2\Bigr)\Bigl(\sum_\alpha|x_{\alpha,j}|^2|y_{\alpha,i}|^2\Bigr)\ge\Bigl(\sum_\alpha w_{\alpha,i}w_{\alpha,j}\Bigr)^2\ge N_{ij}^2.
 \end{aligned}
\] For the remaining condition, define, for all $j\ne i$,
\[
 f_{ij}:=\sum_{\substack{\alpha\\ \supp{w_\alpha}=\{i,j\}}}w_{\alpha,i}^2 .
\]
Only atoms with support $\{i,j\}$ have $w_{\alpha,i}w_{\alpha,j}\ne0$. Hence, again using Cauchy--Schwarz, we have the following inequality:
\[
 N_{ij}\le\sum_{\substack{\alpha\\ \supp{w_\alpha}=\{i,j\}}}w_{\alpha,i}w_{\alpha,j}\le\sqrt{f_{ij}f_{ji}} .
\]
Finally, for all $i$ we have
\[
 \sum_{j\ne i}f_{ij}=\sum_{j\ne i}\ \sum_{\substack{\alpha\\ \supp{w_\alpha}=\{i,j\}}}w_{\alpha,i}^2\le\sum_\alpha w_{\alpha,i}^2=a_i .
\]

\smallskip
\noindent\ref{it:tcp2-ii}$\Rightarrow$\ref{it:tcp2-i}. Put $\delta_i=a_i-\sum_{j\ne i}f_{ij}\ge0$. For $i<j$ consider the qubit triple
\[
 A^{ij}=\begin{pmatrix}f_{ij}&A_{ij}\\A_{ji}&f_{ji}\end{pmatrix},\qquad
 B^{ij}=\begin{pmatrix}f_{ij}&B_{ij}\\\overline{B_{ij}}&f_{ji}\end{pmatrix},\qquad
 C^{ij}=\begin{pmatrix}f_{ij}&C_{ij}\\\overline{C_{ij}}&f_{ji}\end{pmatrix}.
\]
Then $A^{ij}\ge0$, $B^{ij},C^{ij}\succeq0$ because $f_{ij}f_{ji}\ge N_{ij}^2\ge|B_{ij}|^2,|C_{ij}|^2$, and $A_{ij}A_{ji}\ge N_{ij}^2$. By \cref{prop:ppt} with $d=2$, the qubit DOC map with this triple is PPT, hence entanglement breaking \cite{horodecki1996separability}, so that $(A^{ij},B^{ij},C^{ij})\in\TCP_2$ by \cref{prop:tcp-eb}. Comparing entries,
\[
 (A,B,C)=\sum_i\delta_i\,\emb_{\{i\}}(1,1,1)+\sum_{i<j}\emb_{\{i,j\}}(A^{ij},B^{ij},C^{ij}),
\]
where $(1,1,1)=\atom{1}{1}\in\TCP_1$. Hence $(A,B,C)\in\TCP_d^2$ by \eqref{eq:local-sum}.
\end{proof}

The cone $\TCOP_d^2$ admits an analogous characterization, in which the role of the max-comparison matrix \eqref{eq:comparison} is played by a different matrix. For a Hermiticity-preserving DOC triple $(A,B,C)$ with $A\ge0$, define the matrix $N'$ entrywise as
\begin{equation}\label{eq:dec-comparison}
 N'_{ij}:=\begin{cases}
  0, & i=j,\\
  \Bigl(|B_{ij}|+|C_{ij}|-\sqrt{A_{ij}A_{ji}}\Bigr)_+, & i\ne j,
 \end{cases}
\end{equation}
where $t_+=\max\{t,0\}$, and call $\Diag(a)-N'$ the \emph{joint comparison matrix} of the triple. Since $B,C\in\Msa{d}$, $N'$ is symmetric, entrywise nonnegative, and has zero diagonal; in particular, $\Cmp{\Diag(a)-N'}=\Diag(a)-N'$ whenever $a\ge0$.

\begin{theorem}[Factor-width-two criterion for TCOP]\label{thm:tcop2}
Let $(A,B,C)$ be a Hermiticity-preserving DOC triple with common diagonal $a$, and let $N'$ be as in \eqref{eq:dec-comparison} (whenever $A\ge0$). Then the following are equivalent:
\begin{enumerate}[label=(\roman*)]
 \item\label{it:tcop2-i} $(A,B,C)\in\TCOP_d^2$;
 \item\label{it:tcop2-ii} $A\ge0$, and there are $f_{ij}\ge0$ with
 \begin{equation}\label{eq:dec-allocations}
  \sum_{j\ne i}f_{ij}\le a_i,\qquad f_{ij}f_{ji}\ge {N'_{ij}}^2;
 \end{equation}
 \item\label{it:tcop2-iii} $A\ge0$, and the joint comparison matrix $\Diag(a)-N'$ is positive semidefinite.
\end{enumerate}
\end{theorem}

\begin{proof}
The equivalence \ref{it:tcop2-ii}$\Leftrightarrow$\ref{it:tcop2-iii} can be directly deduced from \cref{lem:allocation}, applied to the matrix $H=\Diag(a)-N'$: since $A\ge0$, it has nonnegative diagonal, $|H_{ij}|=N'_{ij}$ for $i\ne j$, and $\Cmp{H}=H$. We prove the remaining implications.

\smallskip
\noindent\ref{it:tcop2-i}$\Rightarrow$\ref{it:tcop2-ii}.
Since $(A,B,C)\in\TCOP_d^2$, it has a decomposition $\sum_{1\le|S|\le2}\emb_S(T_S)$ with $T_S\in\TCOP_{|S|}$. The singleton triples are $T_{\{i\}}=(\delta_i,\delta_i,\delta_i)$ with $\delta_i\ge0$, and for $i<j$ we write $T_{\{i,j\}}=(A^{ij},B^{ij},C^{ij})$. Only $T_{\{i,j\}}$ contributes to the positions $(i,j)$ and $(j,i)$, so
\[
 A_{ij}=A^{ij}_{12},\qquad A_{ji}=A^{ij}_{21},\qquad B_{ij}=B^{ij}_{12},\qquad C_{ij}=C^{ij}_{12}.
\]
Define, for all $i<j$,
\[
 f_{ij}:=A^{ij}_{11},\qquad f_{ji}:=A^{ij}_{22}.
\]
The qubit DOC map with triple $T_{\{i,j\}}$ is positive by \cref{prop:tcop-pos}, so \cref{prop:qubit}\ref{it:qubit-pos} gives $A^{ij}\ge0$, that is, $f_{ij},f_{ji},A_{ij},A_{ji}\ge0$, and
\[
 |B_{ij}|+|C_{ij}|\le\sqrt{f_{ij}f_{ji}}+\sqrt{A_{ij}A_{ji}},\qquad\text{that is,}\qquad N'_{ij}\le\sqrt{f_{ij}f_{ji}} .
\]
Finally, comparing the diagonal entries, for all $i$ we have
\[
 \sum_{j\ne i}f_{ij}=a_i-\delta_i\le a_i .
\]
In particular $a_i\ge0$, and hence $A\ge0$.

\smallskip
\noindent\ref{it:tcop2-ii}$\Rightarrow$\ref{it:tcop2-i}. Put $\delta_i=a_i-\sum_{j\ne i}f_{ij}\ge0$. For $i<j$ consider the qubit triple
\[
 A^{ij}=\begin{pmatrix}f_{ij}&A_{ij}\\A_{ji}&f_{ji}\end{pmatrix},\qquad
 B^{ij}=\begin{pmatrix}f_{ij}&B_{ij}\\\overline{B_{ij}}&f_{ji}\end{pmatrix},\qquad
 C^{ij}=\begin{pmatrix}f_{ij}&C_{ij}\\\overline{C_{ij}}&f_{ji}\end{pmatrix}.
\]
Then $A^{ij}\ge0$, and $|B_{ij}|+|C_{ij}|\le N'_{ij}+\sqrt{A_{ij}A_{ji}}\le\sqrt{f_{ij}f_{ji}}+\sqrt{A_{ij}A_{ji}}$ because $f_{ij}f_{ji}\ge{N'_{ij}}^2$. By \cref{prop:qubit}\ref{it:qubit-pos}, the qubit DOC map with this triple is positive, so that $(A^{ij},B^{ij},C^{ij})\in\TCOP_2$ by \cref{prop:tcop-pos}. Comparing entries,
\[
 (A,B,C)=\sum_i\delta_i\,\emb_{\{i\}}(1,1,1)+\sum_{i<j}\emb_{\{i,j\}}(A^{ij},B^{ij},C^{ij}),
\]
where $(1,1,1)\in\TCOP_1$. Hence $(A,B,C)\in\TCOP_d^2$ by \cref{def:tcop-k}.
\end{proof}

Finally, for $k=2$ the local cones are described by entrywise conditions.

\begin{proposition}\label[proposition]{prop:loc2}
Let $d\ge2$, let $(A,B,C)$ be a Hermiticity-preserving DOC triple with common diagonal $a$, and let $N$ be as in \eqref{eq:joint-N}.
\begin{enumerate}[label=(\roman*)]
 \item\label{it:loc2-tcp} $(A,B,C)\in\LocTCP_d^2$ if and only if
 \begin{equation}\label{eq:ld}
  A\ge0,\qquad a_ia_j\ge N_{ij}^2,\qquad A_{ij}A_{ji}\ge N_{ij}^2\quad(i\ne j).
 \end{equation}
 \item\label{it:loc2-tcop} $(A,B,C)\in\LocTCOP_d^2$ if and only if
 \begin{equation}\label{eq:lp}
  A\ge0,\qquad |B_{ij}|+|C_{ij}|\le\sqrt{a_ia_j}+\sqrt{A_{ij}A_{ji}}\quad(i\ne j).
 \end{equation}
\end{enumerate}
\end{proposition}
\begin{proof}
For $S=\{i,j\}$ with $i\ne j$, the first matrix of the restricted triple $(\restr{A}{S},\restr{B}{S},\restr{C}{S})$ is $\begin{pmatrix}a_i&A_{ij}\\A_{ji}&a_j\end{pmatrix}$, and the off-diagonal entries of the other two are $B_{ij}$ and $C_{ij}$. By \cref{prop:qubit}, the restricted triple lies in $\TCP_2$ if and only if
\begin{equation}\label{eq:ld-pair}
 a_i,a_j,A_{ij},A_{ji}\ge0,\qquad a_ia_j\ge N_{ij}^2,\qquad A_{ij}A_{ji}\ge N_{ij}^2 ,
\end{equation}
and it lies in $\TCOP_2$ if and only if $a_i,a_j,A_{ij},A_{ji}\ge0$ and $|B_{ij}|+|C_{ij}|\le\sqrt{a_ia_j}+\sqrt{A_{ij}A_{ji}}$. Every entry of $A$ occurs in some $\restr{A}{S}$, and the singleton conditions $a_i\ge0$ are implied by those for the pairs. Taking all pairs $S$ gives both assertions.
\end{proof}

We now introduce four different classes of DOC linear maps $\M{d} \to \M{d}$ connected in various ways to the qubit linear maps $\M{2} \to \M{2}.$ We define these properties in terms of the matrix triple parametrizing the map; this connects to the cones of factor widths of TCP triples and their duals. Two of these classes are obtained by imposing the property of entanglement breaking or positivity for every coordinate restriction of the input and output (in the computational basis); we call these maps $2$-local EB and $2$-local positive. Equivalently, these satisfy the PPT property (completely positive and copositive) for every restriction to the same subspace, or decomposability (respectively). The other classes are obtained by taking linear maps that have a decomposition into qubit linear maps: either entanglement breaking or positive.

Recall that a classical map $\Cl{Q}$ \eqref{eq:classical} is the DOC linear map $\PhiT{Q,\dg{Q},\dg{Q}}$. Unsurprisingly, all the properties considered in this paper coincide for the classical maps; the proof is simple and is left to the reader.

\begin{proposition}\label[proposition]{prop:classical}
For $Q\in\Mreal{d}$, the classical map $\Cl{Q}$ satisfies
\begin{align*}
 \Cl{Q}\in\EB&\iff\Cl{Q}\in\PPT\iff\Cl{Q}\in\POS\iff Q\ge0\\
 &\iff \bigl(Q,\dg{Q},\dg{Q}\bigr)\in\TCP_d^2\\
 &\iff \bigl(Q,\dg{Q},\dg{Q}\bigr)\in(\TCP_d^2)\dual.
\end{align*}
\end{proposition}

\begin{definition}\label[definition]{def:qubit-cones}
Let $d\ge2$. A Hermiticity-preserving DOC map $\PhiT{A,B,C}:\M d\to\M d$ is called
\begin{enumerate}[label=(\roman*)]
 \item\label{it:doc-ld} \emph{$2$-local EB} if $(A,B,C)\in\LocTCP_d^2$;
 \item\label{it:doc-web} \emph{width-$2$ entanglement breaking} if $(A,B,C)\in\TCP_d^2$;
 \item\label{it:doc-lp} \emph{$2$-local positive} if $(A,B,C)\in\LocTCOP_d^2$;
 \item\label{it:doc-wpos} \emph{width-$2$ positive} if $(A,B,C)\in\TCOP_d^2$.
\end{enumerate}
The corresponding cones of DOC maps are denoted by $\LocEB_d$, $\WEB_d$, $\LocPOS_d$ and $\WPOS_d$, respectively.
\end{definition}

The names are explained as follows. For $S\subseteq[d]$, the DOC map on $\M{|S|}$ with triple $(\restr{A}{S},\restr{B}{S},\restr{C}{S})$ is the map $X\mapsto\restr{\PhiT{A,B,C}(\emb_S(X))}{S}$, the \emph{restriction} of $\PhiT{A,B,C}$ to the coordinates in $S$. By \cref{prop:tcp-eb,prop:tcop-pos}, a DOC map is $2$-local EB (respectively $2$-local positive) if and only if its restriction to every pair of coordinates is entanglement breaking, equivalently PPT (respectively positive, equivalently decomposable). By \eqref{eq:local-sum} and \cref{def:tcop-k}, it is width-$2$ entanglement breaking (respectively width-$2$ positive) if and only if it is a sum of entanglement-breaking (respectively positive) DOC maps whose triples are of the form $\emb_S(T)$ with $|S|\le2$.

\begin{figure}[ht]
\centering
\begin{tikzpicture}[
  cbox/.style={line width=0.5pt,rounded corners=3pt,inner sep=6pt,
    text width=\dimexpr.5\textwidth-.65cm-12.5pt\relax,minimum height=2.75cm,
    align=flush center,font=\footnotesize},
  ebbox/.style={cbox,draw=blue!55!black,fill=blue!4},
  posbox/.style={cbox,draw=red!60!black,fill=red!4},
  sub/.style={sloped,allow upside down,inner sep=1pt,font=\large},
  dual/.style={{Latex[length=2mm,width=1.5mm]}-{Latex[length=2mm,width=1.5mm]},line width=0.6pt,draw=red!70!black,shorten <=3pt,shorten >=3pt},
  lab/.style={font=\scriptsize,text=black!70,inner sep=2pt}]
 \matrix[column sep=1.3cm,row sep=0.85cm,inner sep=0pt,ampersand replacement=\&]{
 \node[ebbox] (LocEB) {%
   \textbf{$2$-local EB}\\[3pt]
   $\PhiT{A,B,C}\in\LocEB_d\iff(A,B,C)\in\LocTCP_d^2$\\[6pt]
   $A\ge0,\quad a_ia_j\ge N_{ij}^2,\quad A_{ij}A_{ji}\ge N_{ij}^2$\\[4pt]
   {\scriptsize\cref{prop:loc2}\ref{it:loc2-tcp}}};
 \&
 \node[posbox] (WPOS) {%
   \textbf{Width-$2$ positive}\\[3pt]
   $\PhiT{A,B,C}\in\WPOS_d\iff(A,B,C)\in\TCOP_d^2$\\[6pt]
   $A\ge0,\quad \Diag(a)-N'\succeq0$\\[4pt]
   {\scriptsize\cref{thm:tcop2}}};
 \\
 \node[ebbox] (WEB) {%
   \textbf{Width-$2$ EB}\\[3pt]
   $\PhiT{A,B,C}\in\WEB_d\iff(A,B,C)\in\TCP_d^2$\\[6pt]
   $A\ge0,\quad A_{ij}A_{ji}\ge N_{ij}^2,\quad \Diag(a)-N\succeq0$\\[4pt]
   {\scriptsize\cref{thm:tcp2}}};
 \&
 \node[posbox] (LP) {%
   \textbf{$2$-local positive}\\[3pt]
   $\PhiT{A,B,C}\in\LocPOS_d\iff(A,B,C)\in\LocTCOP_d^2$\\[6pt]
   $A\ge0,\quad |B_{ij}|+|C_{ij}|\le\sqrt{a_ia_j}+\sqrt{A_{ij}A_{ji}}$\\[4pt]
   {\scriptsize\cref{prop:loc2}\ref{it:loc2-tcop}}};
 \\
 };
 \draw[dual] (LocEB) -- node[lab,above]{dual} (WPOS);
 \draw[dual] (WEB) -- node[lab,above]{dual} (LP);
 \path (WEB.north) -- node[sub]{$\subseteq$} (LocEB.south);
 \path (WPOS.south) -- node[sub]{$\subseteq$} (LP.north);
\end{tikzpicture}
\caption{The DOC maps in the four cones of \cref{def:qubit-cones}, in terms of the triple $(A,B,C)$ with common diagonal $a$. The conditions on the off-diagonal entries are imposed for all $i\ne j$, where $N_{ij}=\max\{|B_{ij}|,|C_{ij}|\}$ and $N'_{ij}=\bigl(|B_{ij}|+|C_{ij}|-\sqrt{A_{ij}A_{ji}}\bigr)_+$. The cones on the left are on the entanglement-breaking side, and those on the right on the positivity side. The red arrows join each cone to its dual, and the symbols $\subseteq$ denote inclusions.}
\label{fig:doc-characterizations}
\end{figure}
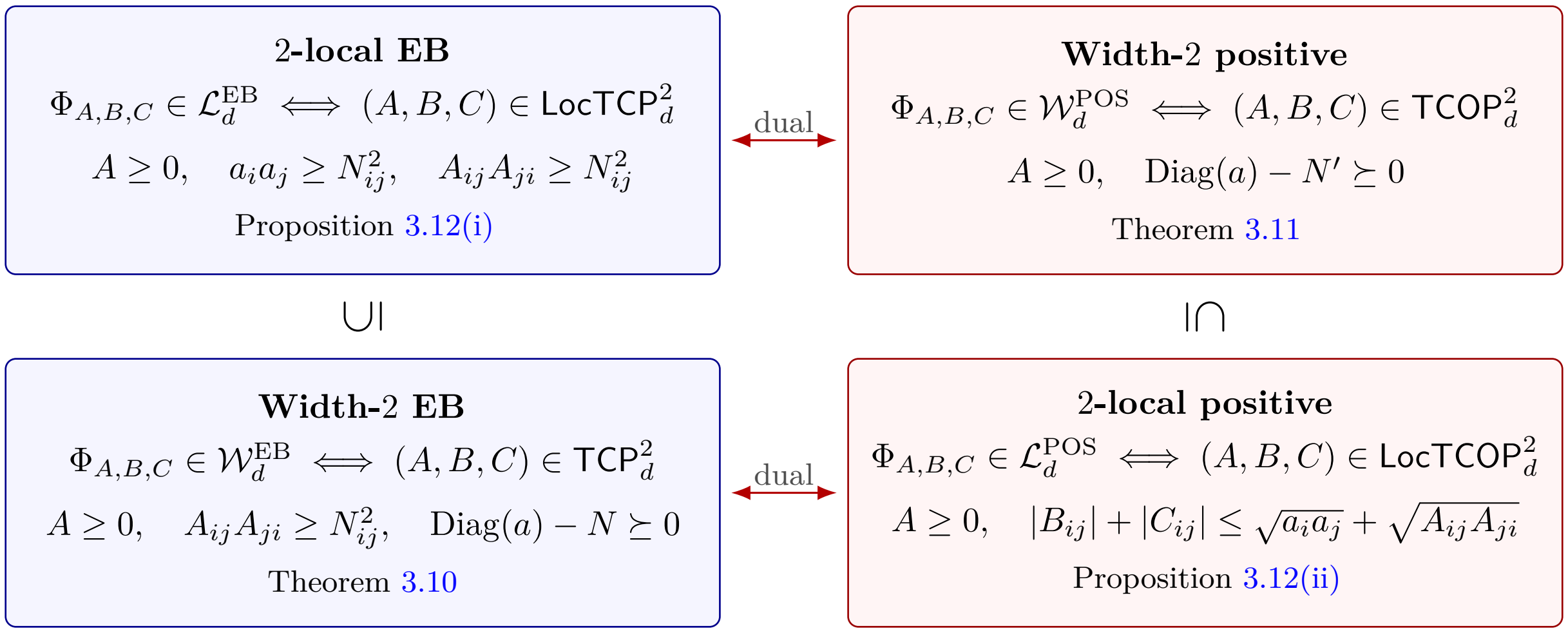

The cones $\TCP_d^2$ and $\TCOP_d^2$ are closed by \cref{thm:tcp2,thm:tcop2}. Hence \cref{prop:tcp-duality} and the bipolar theorem give, with duals taken in $\V_d$ with respect to the Hilbert--Schmidt pairing $\Tr\bigl(\Choi{\Phi}\Choi{\Phi'}\bigr)$ of Choi matrices, which is \eqref{eq:pairing-triples} on triples,
\[
 (\WEB_d)\dual=\LocPOS_d,\qquad(\LocPOS_d)\dual=\WEB_d,\qquad(\WPOS_d)\dual=\LocEB_d,\qquad(\LocEB_d)\dual=\WPOS_d .
\]
The local cones $\LocEB_d$ and $\LocPOS_d$ are described by entrywise conditions, whereas the cones $\WEB_d$ and $\WPOS_d$ involve the positive semidefiniteness of a comparison matrix; see \cref{fig:doc-characterizations}.

\begin{proposition}[Strict inclusions]\label[proposition]{prop:dual-inclusions}
For every $d\ge2$,
\[
 \LocEB_d\subsetneq\LocPOS_d\qquad\text{and}\qquad\WEB_d\subsetneq\WPOS_d=(\LocEB_d)\dual .
\]
For $d\ge3$, all the inclusions
\[
 \WEB_d\subsetneq\EB_d\subsetneq\PPT_d\subsetneq\LocEB_d\qquad\text{and}\qquad\WPOS_d\subsetneq\DEC_d\subsetneq\POS_d\subsetneq\LocPOS_d
\]
are strict.
\end{proposition}
\begin{proof}
Let $d\ge2$. The identity map is positive, so it lies in $\LocPOS_d$. Its restriction to a pair $S$ is the identity map $\M2 \to \M2$, which is not PPT, so the identity map does not lie in $\LocEB_d$. Hence $\LocEB_d\subsetneq\LocPOS_d$, and dually $\WEB_d\subsetneq\WPOS_d$.

Let $d\ge3$. The map $\PhiT{J_d,J_d,J_d}$ is entanglement breaking by \cref{prop:tcp-eb}, since $(J_d,J_d,J_d)=\atom{\ket{\one}}{\ket{\one}}$. Its max-comparison matrix is $2I_d-J_d$, which has the eigenvalue $2-d<0$, so the map does not lie in $\WEB_d$ by \cref{thm:tcp2}. Hence $\WEB_d\subsetneq\EB_d$, and dually $\POS_d\subsetneq\LocPOS_d$. Next, consider the DOC map
\begin{equation}\label{eq:nonpositive}
 \PhiNP:=\PhiT{J_d,\,2I_d-J_d,\,2I_d-J_d},\qquad\text{that is,}\qquad \PhiNP(X)=(\Tr X)\,I_d-\off{X}-\off{X}^{\trans}.
\end{equation}
Its triple has $a_i=A_{ij}=N_{ij}=1$ for all $i\ne j$, so $\PhiNP\in\LocEB_d$ by \eqref{eq:ld}. However, $\PhiNP(J_d)=(d+2)I_d-2J_d$ and $\bra{\one}\PhiNP(J_d)\ket{\one}=d(2-d)<0$, so $\PhiNP$ is not positive. Hence $\PPT_d\subsetneq\LocEB_d$, and dually $\WPOS_d\subsetneq\DEC_d$. Finally, the Choi map $\PhiCh$ on $\M3$, which is the DOC map with triple $(I_3+\ketbra13+\ketbra21+\ketbra32,\,2I_3-J_3,\,I_3)$, is positive but not decomposable \cite{choi1975}. For $d>3$, the same holds for the DOC map on $\M d$ whose triple is the embedding $\emb_{[3]}$ of this triple, since the restriction of a decomposable map to a subset of coordinates is decomposable. Hence $\DEC_d\subsetneq\POS_d$, and dually $\EB_d\subsetneq\PPT_d$.
\end{proof}
\subsection{Example: Depolarizing map}

We conclude the section with a concrete example; for the partial depolarizing maps \cite{King2003depol} (sums of the identity map and the completely depolarizing map), we compute the parameter ranges for which it belongs to each of the cones introduced previously. We can parametrize such maps with $\lambda,\mu\in\R$ in the following way:
\[
 \Phidep(X):=\lambda X+\mu\,(\Tr X)\,I_d .
\]
This map is DOC, with $\Phidep=\PhiT{A,B,C}$ for $A=\lambda I_d+\mu J_d$, $B=\lambda J_d+\mu I_d$ and $C=(\lambda+\mu)I_d$; the common diagonal is $a_i=\lambda+\mu$.

\begin{proposition}\label[proposition]{prop:depolarizing}
 For the partial depolarizing map
 \[
 \Phidep(X)=\lambda X+\mu\,(\Tr X)\,I_d ,
\] we have the following equivalences.
\begin{enumerate}[label=(\roman*)]
 \item\label{it:dep-ld} $\Phidep\in\LocEB_d$ if and only if $\mu\ge0$ and $-\tfrac{\mu}{2}\le\lambda\le\mu$;
 \item\label{it:dep-web} $\Phidep\in\WEB_d$ if and only if $\mu\ge0$ and $-\tfrac{\mu}{d}\le\lambda\le\tfrac{\mu}{\max\{1,d-2\}}$;
 \item\label{it:dep-lp} $\Phidep\in\LocPOS_d$ if and only if $\mu\ge0$ and $\lambda\ge-\mu$, which is also the range in which $\Phidep$ is positive;
 \item\label{it:dep-wpos} $\Phidep\in\WPOS_d$ if and only if $\mu\ge0$, $\lambda\ge-\mu$ and $(d-2)\lambda\le d\mu$.
\end{enumerate}
The ranges in \ref{it:dep-ld} and \ref{it:dep-lp} are independent of $d$.
\end{proposition}
\begin{proof}
\smallskip
\noindent\ref{it:dep-ld}. To compute when $\Phidep\in\LocEB_d$, we can check the conditions \eqref{eq:ld}, which read
\begin{alignat*}{3}
 A&\ge0&&:\quad \lambda+\mu\ge0\ \text{ and }\ \mu\ge0,\\
 a_ia_j&\ge N_{ij}^2&&:\quad (\lambda+\mu)^2\ge\lambda^2&&\iff \mu(2\lambda+\mu)\ge0,\\
 A_{ij}A_{ji}&\ge N_{ij}^2&&:\quad \mu^2\ge\lambda^2&&\iff|\lambda|\le\mu .
\end{alignat*}
If $\mu=0$ these force $\lambda=0$. If $\mu>0$ the second condition is $\lambda\geq-\mu/2$, which implies $\lambda+\mu\geq0$.

\smallskip
\noindent\ref{it:dep-web}. We will use the characterization in terms of the max-comparison matrix (see \cref{thm:tcp2}\ref{it:tcp2-iii}), which includes the following conditions:
\begin{alignat*}{3}
 A&\ge0&&:\quad \mu\ge0\ \text{ and }\ \lambda+\mu\ge0,\\
 A_{ij}A_{ji}&\ge N_{ij}^2&&:\quad \mu^2\ge\lambda^2&&\iff|\lambda|\le\mu,\\
 \Cmp{A,B,C}&\succeq0&&:\quad (\lambda+\mu+|\lambda|)I_d-|\lambda|J_d\succeq0.
\end{alignat*}
The max-comparison matrix has eigenvalues $\lambda+\mu+|\lambda|$ (with multiplicity $d-1$) and $\lambda+\mu-(d-1)|\lambda|$.

For $\lambda\ge0$ these conditions reduce to $\mu+2\lambda\ge0$ and $\mu-(d-2)\lambda\ge0$, that is, $(d-2)\lambda\le\mu$; combining this with $\lambda\le\mu$ shows that $\lambda\le\mu/\max\{1,d-2\}$. For $\lambda<0$, we have $\mu\ge0$ and $\mu+d\lambda\ge0$, that is, $\lambda\ge-\mu/d$, which implies $|\lambda|\le\mu$.

\smallskip
\noindent\ref{it:dep-lp}. We have to check the entrywise conditions from \eqref{eq:lp}:
\[
 \mu\ge0,\qquad \lambda+\mu\ge0,\qquad |\lambda|\le(\lambda+\mu)+\mu .
\]
The last inequality is redundant; for $\lambda\ge0$ the last inequality is just $\mu \geq 0$, and for $\lambda<0$ it is equivalent to $\lambda + \mu \geq 0.$ This is also the positivity range: for a unit vector $\ket{v} \in \mathbb{C}^d$, the matrix $\Phidep(\proj v)=\lambda\proj v+\mu I_d$ has the eigenvalues $\lambda+\mu$ and $\mu$, so $\Phidep$ is positive if and only if $\mu\ge0$ and $\lambda+\mu\ge0$.

\smallskip
\noindent\ref{it:dep-wpos}. We will use the characterization in terms of the joint comparison matrix (see \cref{thm:tcop2}\ref{it:tcop2-iii}). Entrywise nonnegativity of $A$ means $\mu\ge0$ and $\lambda+\mu\ge0$, and $N'_{ij}=s:=(|\lambda|-\mu)_+$ for every $i\ne j$. The matrix $\Diag(a)-N'=(\lambda+\mu+s)I_d-sJ_d$ has eigenvalues $\lambda+\mu+s$ and $\lambda+\mu-(d-1)s$.

If $|\lambda|\le\mu$ then $s=0$ and the condition holds. If $\lambda<-\mu$ then $A\not\ge0$. If $\lambda>\mu$ the condition is $\lambda+\mu\ge(d-1)(\lambda-\mu)$, that is, $(d-2)\lambda\le d\mu$.
\end{proof}

\begin{remark}
The identity map ($\lambda=1$, $\mu=0$) lies in $\LocPOS_d$ but not in $\LocEB_d$, $\WEB_d$ or $\WPOS_d$ (for $d\ge3$).
\end{remark}

\begin{figure}[ht]
\centering
\begin{tikzpicture}[x=1.05cm,y=0.62cm,
  rng/.style={{Latex[length=1.8mm,width=1.4mm]}-{Latex[length=1.8mm,width=1.4mm]},draw=black!45,line width=0.5pt},
  guide/.style={draw=black!40,dotted,line width=0.4pt},
  name/.style={font=\small,above=1pt,inner sep=1pt,fill=white}]
 \def\tA{0}\def\tB{1.7}\def\tC{3.2}\def\tO{4.5}\def\tD{6}\def\tE{7.6}\def\tF{9.4}\def\tG{11.4}
 \draw[-{Latex[length=2mm]}] (\tA-0.3,0) -- (\tG+0.7,0) node[right]{$\lambda$};
 \foreach \t/\l in {\tA/{-\frac{1}{d-1}},\tB/{-\frac{1}{2d-1}},\tC/{-\frac{1}{d^2-1}},\tO/{0},\tD/{\frac{1}{(d-1)^2}},\tE/{\frac{1}{d+1}},\tF/{\frac{1}{d-1}},\tG/{1}}
   \draw (\t,-0.15) -- (\t,0.15) node[above,font=\footnotesize]{$\l$};
 \draw[guide] (\tA,-0.2) -- (\tA,-2.1);
 \draw[guide] (\tG,-0.2) -- (\tG,-3.1);
 \draw[guide] (\tF,-0.2) -- (\tF,-2.1);
 \draw[guide] (\tC,-0.2) -- (\tC,-6.1);
 \draw[guide] (\tB,-0.2) -- (\tB,-4.1);
 \draw[guide] (\tE,-0.2) -- (\tE,-5.1);
 \draw[guide] (\tD,-0.2) -- (\tD,-6.1);
 \draw[rng] (\tA,-1) -- node[name]{positive $=$ decomposable $=$ $2$-local positive} (\tG,-1);
 \draw[rng] (\tA,-2) -- node[name]{width-$2$ positive} (\tF,-2);
 \draw[rng] (\tC,-3) -- node[name]{completely positive} (\tG,-3);
 \draw[rng] (\tB,-4) -- node[name]{$2$-local EB} (\tE,-4);
 \draw[rng] (\tC,-5) -- node[name]{PPT $=$ entanglement breaking} (\tE,-5);
 \draw[rng] (\tC,-6) -- node[name]{width-$2$ EB} (\tD,-6);
\end{tikzpicture}
\caption{Membership of the trace-preserving depolarizing maps $X\mapsto\lambda X+(1-\lambda)(\Tr X)\,I_d/d$, that is,$\Phidep$ with the constraint $\lambda+d\mu=1$, as the parameter $\lambda$ varies. The ranges of the $2$-local and width-$2$ classes are those of \cref{prop:depolarizing}, with $\lambda/\mu=d\lambda/(1-\lambda)$. The Choi matrix $\lambda\proj{\Omega}+\mu I$ gives complete positivity for $\lambda\ge-1/(d^2-1)$, and its partial transpose $\lambda F+\mu I$ gives complete copositivity for $-1/(d-1)\le\lambda\le1/(d+1)$; the PPT maps are entanglement breaking since the Choi matrices are isotropic. Every positive map in the family is decomposable, since the reduction map $\lambda=-1/(d-1)$ is completely copositive.}
\label{fig:depolarizing}
\end{figure}
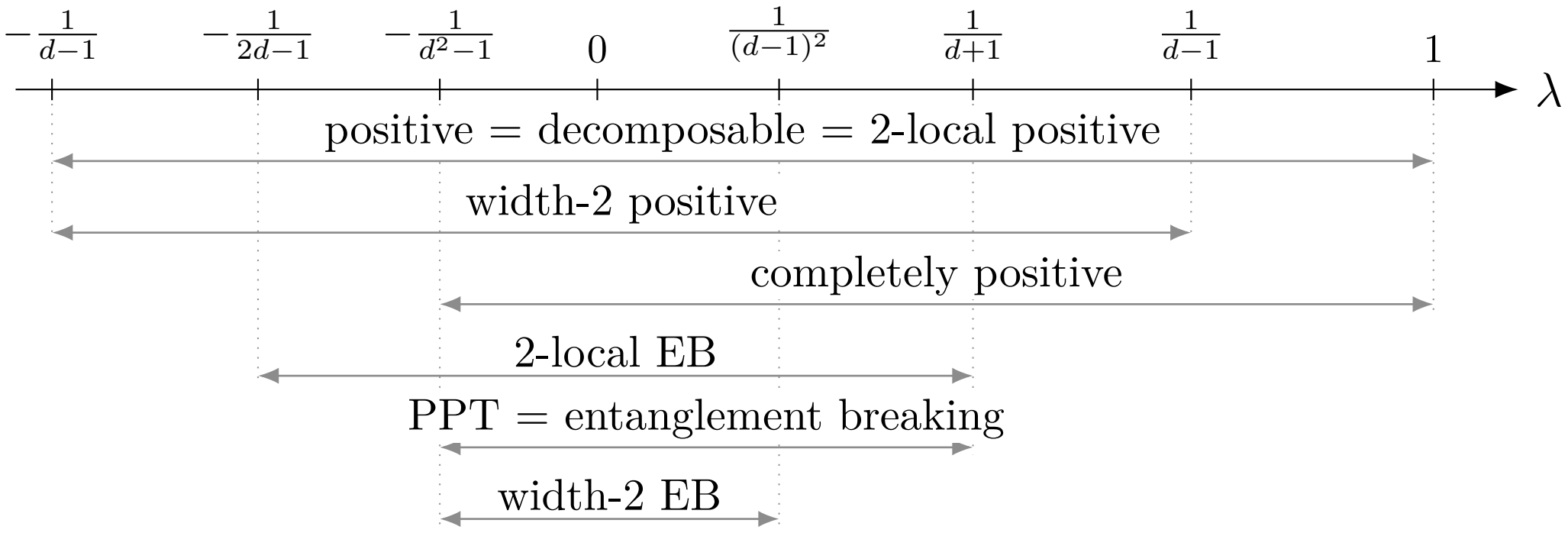

\section{Compositions of DOC maps}\label{sec:three}
Recall from \eqref{eq:composition} that the composition of two DOC maps is again DOC: for $\Phi=\PhiT{A,B,C}$ and $\Phi'=\PhiT{A',B',C'}$ one has $\Phi\circ\Phi'=\PhiT{P,U,V}$ with $P=AA'$. In this section, we establish composition results about DOC linear maps, a consequence of our results is that the entanglement breaking index of PPT DOC maps is at most $3$ (independent of the dimension). This contrasts with maps without symmetry: the best known bound on the entanglement breaking index of PPT maps on $\M d$ is $2d-3$ \cite{henry2026uniform} (see also \cite{turturean2026ppt,park2026every}), and no bound independent of $d$ exists, since for every $k$ there are PPT channels with entanglement breaking index exactly $k+1$ \cite{correia2026pptk}. In the DOC case, we even show a much stronger result, the composition of $3$ linear maps, where a PPT map is sandwiched between 2-local EB maps is a width-$2$ entanglement breaking map.

Let us start by mentioning the following proposition about composition of maps. The proof can be easily deduced from the definitions, and by noting that the compositions, $\EB \circ \POS, \POS\circ\EB \subseteq \EB;$ hence we skip it.
\begin{proposition}\label[proposition]{prop:ld-wpos}
For all $d\geq 2$, we have
\begin{equation}
 \LocEB_d\circ(\WPOS_d)\subseteq\WEB_d,
 \qquad (\WPOS_d)\circ\LocEB_d\subseteq\WEB_d.
\end{equation}
\end{proposition}

We shall also use that the $2$-local EB maps are closed under compositions, and hence form a semigroup.

\begin{lemma}\label[lemma]{lem:ld-semigroup}
If $\Phi,\Phi'\in\LocEB_d$, then $\Phi\circ\Phi'\in\LocEB_d$.
\end{lemma}
\begin{proof}
Let $\Phi=\PhiT{A,B,C}$ and $\Phi'=\PhiT{A',B',C'}$, with common diagonals $a$ and $a'$, and let $\Phi\circ\Phi'=\PhiT{P,U,V}$ be as in \eqref{eq:composition}, with $p=\diag P$. Since $A,A'\ge0$, also $P=AA'\ge0$. Fix $i\ne j$, and write $m:=\max\{|B_{ij}|,|C_{ij}|\}$ and $m':=\max\{|B'_{ij}|,|C'_{ij}|\}$. By \eqref{eq:composition} and the triangle inequality, $\max\{|U_{ij}|,|V_{ij}|\}\le2mm'$. Keeping only two terms in each entry of $P=AA'$,
\begin{align*}
 p_i&\ge a_ia'_i+A_{ij}A'_{ji}, & p_j&\ge a_ja'_j+A_{ji}A'_{ij},\\
 P_{ij}&\ge a_iA'_{ij}+A_{ij}a'_j, & P_{ji}&\ge a_jA'_{ji}+A_{ji}a'_i .
\end{align*}
The Cauchy--Schwarz inequality $\sqrt{(\alpha+\beta)(\gamma+\delta)}\ge\sqrt{\alpha\gamma}+\sqrt{\beta\delta}$ for $\alpha,\beta,\gamma,\delta\ge0$, together with the inequalities \eqref{eq:ld} for both factors, gives
\begin{align*}
 \sqrt{p_ip_j}&\ge\sqrt{a_ia_j}\sqrt{a'_ia'_j}+\sqrt{A_{ij}A_{ji}}\sqrt{A'_{ij}A'_{ji}}\ge2mm',\\
 \sqrt{P_{ij}P_{ji}}&\ge\sqrt{a_ia_j}\sqrt{A'_{ij}A'_{ji}}+\sqrt{A_{ij}A_{ji}}\sqrt{a'_ia'_j}\ge2mm'.
\end{align*}
Hence $(P,U,V)$ satisfies \eqref{eq:ld}, that is, $\Phi\circ\Phi'\in\LocEB_d$ by \cref{prop:loc2}.
\end{proof}

\subsection{PPT cubed is EB for DOC maps}
In this section, we prove our first main result from \eqref{eq:intro-inclusions}: the composition of three maps, the exterior ones from $\LocEB_d$ and the middle one from $\PPT_d$, is entanglement breaking (actually $\WEB_d$). The strategy is dictated by \cref{thm:tcp2}: for the output triple $(P,U,V)$ of the composition we must produce scalar allocations $f_{ij}$ that satisfy the necessary inequalities for $\WEB_d$ membership. The allocations are constructed from the three factors, and the inequalities are verified by a one-coordinate PSD inequality that is applied to the middle factor, which we prove next.

\begin{lemma}\label[lemma]{lem:star}
Let $H\in\Msa d$ with $H\succeq0$, let $r\in\R^d_{\geq0}$, and fix $i\in[d]$. Then
\begin{equation}\label{eq:star}
    \la r\big| \ |H| \ \big|r\ra \geq\ 4\,r_i\sum_{j\neq i}|H_{ij}|\,r_j ,
\end{equation}
where $|H|:=(|H_{ij}|)_{i,j\in [d]}$ is the entrywise absolute value of $H$.
\end{lemma}

\begin{proof}
First, note that the matrix $|H|$ itself does not need to be positive semidefinite. For fixed $i\in[d]$, let us define $z\in\C^d$ by 
    $$z_j:=\begin{cases}
        -r_i & \text{if $j=i$,}\\
        r_j\,\overline{H_{ij}}/|H_{ij}| & \text{if $j\neq i$ and $H_{ij}\neq 0$,}\\
        r_j & \text{otherwise.}
    \end{cases}$$
In particular, $|z_j|=r_j$ for all $j$. In the expansion $\bra zH\ket z=\sum_{j,k}\overline{z_j}H_{jk}z_k$, the term $j=k=i$ equals $H_{ii}r_i^2$, and for $j\neq i$ the two cross terms involving $i$ and $j$ are
\begin{equation*}
 \overline{z_i}H_{ij}z_j+\overline{z_j}H_{ji}z_i=-r_iH_{ij}\,r_j\frac{\overline{H_{ij}}}{|H_{ij}|}-r_j\frac{H_{ij}}{|H_{ij}|}\overline{H_{ij}}\,r_i=-2\,r_i|H_{ij}|r_j
\end{equation*}
when $H_{ij}\neq0$, and $0=-2r_i|H_{ij}|r_j$ otherwise. The remaining terms, with $j,k\neq i$, form a real number bounded in modulus by $\sum_{j,k\neq i}|H_{jk}|r_jr_k$. Since $H\succeq0$, one can estimate as
\begin{equation*}
 0\leq \bra zH\ket z\leq H_{ii}r_i^2-2r_i\sum_{j\neq i}|H_{ij}|r_j+\sum_{j,k\neq i}|H_{jk}|r_jr_k .
\end{equation*}
On the other hand, $r^{\trans}|H|r=H_{ii}r_i^2+2r_i\sum_{j\neq i}|H_{ij}|r_j+\sum_{j,k\neq i}|H_{jk}|r_jr_k$. Subtracting the previous two displayed equations gives $r^{\trans}|H|r-4r_i\sum_{j\neq i}|H_{ij}|r_j\geq \bra zH\ket z \geq0$, which is \eqref{eq:star}.
\end{proof}
\begin{remark}\label[remark]{rem:star-sharp}
The constant $4$ in \eqref{eq:star} cannot be replaced by any $c>4$,
in any dimension $d\ge2$ and for any choice of $i\in[d]$, even if $H$
is itself
entrywise nonnegative.
To see this, let $J_d=\ketbra{\one}{\one}$ be the all-ones matrix, which
is positive semidefinite of rank one and satisfies $|J_d|=J_d$. Write
$s:=\sum_{j\ne i}r_j$. For $H=J_d$ the two sides of \eqref{eq:star} are
$$
 r^{\trans}|J_d|\,r=\Bigl(\sum_{j}r_j\Bigr)^2=(r_i+s)^2,
 \qquad
 4\,r_i\sum_{j\ne i}|(J_d)_{ij}|\,r_j=4r_is,
$$
so the constant $4$ in \eqref{eq:star} becomes sharp by choosing $r_i=s$.
\end{remark}

Let us now state and prove the three factor theorem. For three maps $\Phi_r=\PhiT{A_r,B_r,C_r}\in\V_d$, $r=1,2,3$, with common diagonals $a_r$, we write
\begin{equation}\label{eq:three-output}
 \begin{gathered}
 \Phi_3\circ\Phi_2\circ\Phi_1=\PhiT{P,U,V},\qquad P=A_3A_2A_1,\qquad p=\diag P,\\
 M_{ij}:=\max\{|U_{ij}|,|V_{ij}|\}\quad(i\neq j),
 \end{gathered}
\end{equation}
so that $M$ is the matrix $N$ of \eqref{eq:joint-N} for the output triple. Composition is read from right to left, so $\Phi_1$ acts first and $\Phi_3$ acts last.

\begin{theorem}\label[theorem]{thm:three}
Let $\Phi_1,\Phi_3\in\LocEB_d$ and $\Phi_2\in\PPT_d$, all in the same basis. Then
\begin{equation}\label{eq:three-conclusion}
 \LocEB_d\circ\PPT_d\circ\LocEB_d\subseteq\WEB_d .
\end{equation}
In particular $\Phi_3\circ\Phi_2\circ\Phi_1$ is entanglement breaking, with the explicit decomposition of \cref{thm:tcp2} and \cref{prop:tcp-eb}.
\end{theorem}

\begin{proof}
We use the notation \eqref{eq:three-output} and define
\begin{equation}\label{eq:three-allocation}
 R_{ij}:=\sqrt{(A_3)_{ij}(A_1)_{ji}}\quad(i,j\in[d]),\qquad f_{ij}:=2R_{ii}R_{ij}\bigl(|(B_2)_{ij}|+|(C_2)_{ij}|\bigr)\quad(i\neq j).
\end{equation}
We will prove
\begin{equation}\label{eq:three-budgets}
 \sum_{j\neq i}f_{ij}\leq p_i\quad\text{for all }i,\qquad f_{ij}f_{ji}\geq M_{ij}^2\quad\text{for all }i\neq j ,
\end{equation}
so that $(f_{ij})_{i\neq j}$ are allocations for $(P,U,V)$, and consequently \eqref{eq:three-conclusion} holds.
Note that $R_{ii}=\sqrt{a_{3,i}a_{1,i}}$, that $R$ is in general not symmetric, and that $f_{ij}\neq f_{ji}$ in general: the allocations split the \emph{diagonal} mass at the two ends of the unordered edge $\{i,j\}$; the directed population entries $P_{ij},P_{ji}$ are handled separately by \cref{thm:tcp2}.

The proof is divided into four steps. Step~1 proves the row-sum inequalities in \eqref{eq:three-budgets} using the AM--GM inequality and \cref{lem:star}; Step~2 bounds the off-diagonal entries of the output triple; Step~3 proves the edge-product inequalities in \eqref{eq:three-budgets} using the local inequalities \eqref{eq:ld} for the outer factors; Step~4 combines these bounds with \cref{lem:ld-semigroup} and \cref{thm:tcp2} to conclude \eqref{eq:three-conclusion}.

\noindent\emph{Step 1: the row budgets.} Fix  a row $i \in [d]$ and let $r=r^{(i)}\in\R^d_{\geq0}$ be the $i$-th row vector $r_j:=R_{ij}$. Expanding the matrix product and symmetrizing the two summation indices,
\begin{align}
 p_i=\sum_{j,k}(A_3)_{ij}(A_2)_{jk}(A_1)_{ki}
 &=\frac12\sum_{j,k}\Bigl((A_3)_{ij}(A_2)_{jk}(A_1)_{ki}+(A_3)_{ik}(A_2)_{kj}(A_1)_{ji}\Bigr)\notag\\
 &\geq\sum_{j,k}\sqrt{(A_3)_{ij}(A_1)_{ji}}\,\sqrt{(A_3)_{ik}(A_1)_{ki}}\,\sqrt{(A_2)_{jk}(A_2)_{kj}}\notag\\
 &=\sum_{j,k}r_jr_k\sqrt{(A_2)_{jk}(A_2)_{kj}},\label{eq:population-pairing}
\end{align}
where the inequality is the AM--GM inequality applied to each pair of nonnegative summands (all matrix entries are nonnegative since the three maps are in $\LocEB_d$). Since $\Phi_2$ is PPT, \eqref{eq:ppt} gives $\sqrt{(A_2)_{jk}(A_2)_{kj}}\geq|(B_2)_{jk}|$ and $\geq|(C_2)_{jk}|$ for $j\neq k$, and for $j=k$ both sides equal $a_{2,j}$. As the coefficients $r_jr_k$ are nonnegative,
\begin{equation}\label{eq:path-bounds}
 p_i\geq r^{\trans}|B_2|\,r\qquad\text{and}\qquad p_i\geq r^{\trans}|C_2|\,r .
\end{equation}
The matrices $B_2$ and $C_2$ are PSD, again because $\Phi_2$ is PPT. Applying \cref{lem:star} to $H=B_2$ and to $H=C_2$, with the same vector $r$ and the same coordinate $i$, and averaging the two resulting bounds, we obtain
\begin{equation*}
 p_i\geq 2r_i\sum_{j\neq i}\bigl(|(B_2)_{ij}|+|(C_2)_{ij}|\bigr)r_j=2R_{ii}\sum_{j\neq i}R_{ij}\bigl(|(B_2)_{ij}|+|(C_2)_{ij}|\bigr)=\sum_{j\neq i}f_{ij},
\end{equation*}
proving the first inequality in \eqref{eq:three-budgets}.

\noindent\emph{Step 2: off-diagonal entries.} Fix $i\neq j$ and abbreviate $b_r:=(B_r)_{ij}$, $c_r:=(C_r)_{ij}$ and $m_r:=\max\{|b_r|,|c_r|\}$ for $r=1,2,3$. Using the DOC composition formulas \eqref{eq:composition}, the off-diagonal entries of the output triple are
\begin{align*}
 U_{ij}&=b_3b_2b_1+b_3c_2\overline{c_1}+c_3\overline{c_2}\,b_1+c_3\overline{b_2}\,\overline{c_1},\\
 V_{ij}&=b_3b_2c_1+b_3c_2\overline{b_1}+c_3\overline{c_2}\,c_1+c_3\overline{b_2}\,\overline{b_1}.
\end{align*}
Grouping the terms according to the middle entry, the triangle inequality gives
\begin{equation}\label{eq:three-demand}
 M_{ij}\leq2m_1m_3\bigl(|b_2|+|c_2|\bigr).
\end{equation}

\noindent\emph{Step 3: the edge products.} The inequalities \eqref{eq:ld} for the outer factors give $m_1\leq\sqrt{a_{1,i}a_{1,j}}$, $m_3\leq\sqrt{a_{3,i}a_{3,j}}$ and $m_1\leq\sqrt{(A_1)_{ij}(A_1)_{ji}}$, $m_3\leq\sqrt{(A_3)_{ij}(A_3)_{ji}}$. Multiplying the first pair and the second pair separately,
\begin{equation}\label{eq:endpoint-bounds}
 m_1m_3\leq\sqrt{a_{3,i}a_{1,i}}\sqrt{a_{3,j}a_{1,j}}=R_{ii}R_{jj}\qquad\text{and}\qquad m_1m_3\leq\sqrt{(A_3)_{ij}(A_1)_{ji}}\sqrt{(A_3)_{ji}(A_1)_{ij}}=R_{ij}R_{ji} .
\end{equation}
Since $B_2,C_2\in\Msa{d}$, $|(B_2)_{ji}|=|b_2|$ and $|(C_2)_{ji}|=|c_2|$, so by \eqref{eq:endpoint-bounds} and \eqref{eq:three-demand},
\begin{equation*}
 f_{ij}f_{ji}=4R_{ii}R_{jj}R_{ij}R_{ji}\,\bigl(|b_2|+|c_2|\bigr)^2\geq4(m_1m_3)^2\bigl(|b_2|+|c_2|\bigr)^2\geq M_{ij}^2 .
\end{equation*}
This proves the second inequality in \eqref{eq:three-budgets}.

\noindent\emph{Step 4: conclusion.} The middle factor is in $\LocEB_d$ since $\PPT_d\subseteq\LocEB_d$, so all three factors are in $\LocEB_d$ and $\Phi_3\circ\Phi_2\circ\Phi_1\in\LocEB_d$ by \cref{lem:ld-semigroup}. Hence $P\geq0$ and $P_{ij}P_{ji}\geq M_{ij}^2$ for $i\neq j$. Together with the allocations \eqref{eq:three-budgets}, condition \ref{it:tcp2-ii} of \cref{thm:tcp2} is satisfied, and $\Phi_3\circ\Phi_2\circ\Phi_1\in\WEB_d$ by \cref{def:qubit-cones}\ref{it:doc-web}. The last assertion follows from \cref{thm:tcp2} and \cref{prop:tcp-eb}.
\end{proof}

\begin{corollary}\label[corollary]{cor:three}
Every composition of three PPT DOC maps in a common basis belongs to $\WEB_d$, and is in particular entanglement breaking. More generally, an ordered product $\Phi_1\circ\cdots\circ\Phi_n$ of maps in $\LocEB_d$, $n\geq3$, belongs to $\WEB_d$ as soon as some interior factor $\Phi_k$, $1<k<n$, is PPT.
\end{corollary}
\begin{proof}
The first assertion follows from noting that $\PPT_d \subseteq \LocEB_d.$ Since $1<k<n$, the products $\Psi_3:=\Phi_1\circ\cdots\circ\Phi_{k-1}$ and $\Psi_1:=\Phi_{k+1}\circ\cdots\circ\Phi_n$ are nonempty, so they lie in $\LocEB_d$ by the semigroup property \cref{lem:ld-semigroup}. Hence $\Phi_1\circ\cdots\circ\Phi_n=\Psi_3\circ\Phi_k\circ\Psi_1\in\WEB_d$ by \cref{thm:three}.
\end{proof}

\begin{remark}
Without the covariance assumption, the first assertion of \cref{cor:three} fails: for every $k$ there are unital PPT channels $\Phi$ such that $\Phi^k$ is not entanglement breaking \cite{correia2026ppt3,correia2026pptk}. The Choi matrices of these channels are invariant under both partial transpositions. By \eqref{eq:choi}, $\ChoiT{A,B,C}^\ptrans=\ChoiT{A,C,B}$ and $\ChoiT{A,B,C}^\trans=\ChoiT{A,B^\trans,C^\trans}$, so the Choi matrix of a Hermiticity-preserving DOC map has this invariance exactly when $B=C$ is real symmetric. For such maps, PPT is the same as complete positivity, and \cref{cor:three} applies to them. Hence it is the diagonal orthogonal covariance, and not the invariance under partial transposition, that bounds the index.
\end{remark}

\begin{remark}
The hypotheses of the theorem are sharp, and positivity of the outer factors is not needed.
\begin{enumerate}
 \item \emph{The outer factors need not be positive.} For $d\ge3$, both $\PhiNP$ of \eqref{eq:nonpositive} and the star map $\Phi_W$ of \cref{ex:optimality} lie in $\LocEB_d$ but are not positive: for $\PhiNP$ this follows from $\bra{\one}\PhiNP(J_d)\ket{\one}=d(2-d)<0$, while for $\Phi_W$ the left-hand side of \eqref{eq:tcop} equals $2-d<0$ at $x=(1,-1,\ldots,-1)^{\trans}$ and $y=\ket \one$. Consequently, by \cref{thm:three}, $\PhiNP\circ\Phi_2\circ\PhiNP$ and $\Phi_W\circ\Phi_2\circ\Phi_W$ belong to $\WEB_d$ for every PPT DOC map $\Phi_2$. In particular, complete positivity and separability of the output are \emph{conclusions} of the construction, not hypotheses. For instance, taking $\Phi_2=\PhiT{J_d,J_d,J_d}$ and the star matrix $W$ of \cref{ex:optimality}, we have $P=WJ_dW=ss^{\trans}$ with $s=W\ket{\one}=(d,2,\ldots,2)^{\trans}$, and on each center--leaf pair the entries of $U$ and $V$ are $U_{1j}=U_{j1}=V_{1j}=V_{j1}=4$, while the off-diagonal entries on leaf--leaf pairs vanish; hence $M_{1j}=4$. The max-comparison matrix therefore has leaf block $4I_{d-1}$ and Schur complement at the center $d^2-(d-1)\cdot4^2/4=(d-2)^2\geq0$, so it is positive semidefinite, in agreement with \cref{thm:three}.
 \item \emph{The sandwich structure is needed.} With a single outer factor, even complete positivity fails for $d\geq3$:
 \begin{equation*}
  \LocEB_d\circ\PPT_d\not\subseteq\CP\qquad\text{and}\qquad\PPT_d\circ\LocEB_d\not\subseteq\CP .
 \end{equation*}
 Indeed, let $d\ge3$ and let $W$ be the star matrix of \cref{ex:optimality}. For $\Phi_W\circ\PhiT{J_d,J_d,J_d}$ the population matrix is $WJ_d=s\bra{\one}$ with $s=(d,2,\ldots,2)^{\trans}$, so the common output diagonal is $s$, the center--leaf entries of $U$ and $V$ are $2$ in both directions, and the leaf--leaf off-diagonal entries vanish. The coherence matrix $U$ therefore satisfies $x^{\trans}Ux=d+2(d-1)-4(d-1)=2-d<0$ for $x=(1,-1,\ldots,-1)^{\trans}$, so $U\not\succeq0$ and the composition is not CP by \eqref{eq:cp}. The same matrix $U$ arises for $\PhiT{J_d,J_d,J_d}\circ\Phi_W$. Since $\Phi_W\in\LocEB_d$ and $\PhiT{J_d,J_d,J_d}\in\PPT_d$, both non-inclusions follow.
 \item \emph{The middle factor cannot be taken in $\LocEB_d$.} Indeed, \cref{ex:optimality} shows that $\Phi_W^3\notin\CP$ for $d\geq3$. Because $\Phi_W\in\LocEB_d$ and $\WEB_d\subseteq\EB_d\subseteq\CP$, the conclusion would fail if the middle factor were allowed in $\LocEB_d$. The proof uses from the middle factor only the PSD matrices $B_2$ and $C_2$ provided by the PPT assumption, whose off-diagonal moduli are dominated by the geometric means $\sqrt{(A_2)_{jk}(A_2)_{kj}}$ of its populations. In \cref{sec:four}, \cref{lem:gram} provides a single PSD Gram matrix with the same role for a product of two $2$-local EB maps, using only the population matrices $A_2,A_3$.
 \item \emph{Neither family of local inequalities can be dropped for the outer factors.} Take $d=2$, $\Phi_2=\PhiT{J_2,J_2,J_2}$ and $\Phi_1=\Phi_3=\PhiT{A,B,C}$. If $A=B=C=\left(\begin{smallmatrix}\varepsilon&1\\1&\varepsilon\end{smallmatrix}\right)$ with $0\leq\varepsilon<1$, then $A\ge0$ and $A_{12}A_{21}=1=N_{12}^2$, but $a_1a_2=\varepsilon^2<1=|B_{12}|^2$. The composition has population matrix $(1+\varepsilon)^2J_2$ and coherence matrix
 \[
  U=\begin{pmatrix}(1+\varepsilon)^2&4\\4&(1+\varepsilon)^2\end{pmatrix},
 \]
 which is not PSD since $(1+\varepsilon)^2<4$. If instead $A=I_2$ and $B=C=J_2$, then $a_1a_2=1=N_{12}^2$, but $A_{12}A_{21}=0<1$; the composition has population matrix $J_2$ and coherence matrix $\begin{pmatrix}1&4\\4&1\end{pmatrix}\not\succeq0$. In both cases the composition is not CP by \eqref{eq:cp}.
\end{enumerate}
\end{remark}

\subsection{Composition of $2$-local EB maps}\label{sec:four}

In this section, we study the entanglement behavior of iterated composition of maps from $\LocEB_d$. We show that composition between any four linear maps in $\LocEB_d$ becomes EB while three maps may not be even CP. In particular, any map from $\LocEB_d$ (although not even positive) has entanglement breaking index up to $4$, and this bound is attained in this class. 

As before, we set $\Phi_r=\PhiT{A_r,B_r,C_r}\in\V_d$, $r=1,\ldots, 4$. Let us begin with a lemma that shows entrywise conditions on a Gram matrix built from the middle factors $\Phi_3 \circ \Phi_2$.

{

\begin{lemma}\label[lemma]{lem:gram}
Let $\Phi_2,\Phi_3\in\LocEB_d$, put $Q=A_3A_2$, and consider the Gram matrix $G=\alpha \alpha^{\trans}$ where
\begin{equation}\label{eq:gram}
 \alpha_{ij}:=\sqrt{(A_3)_{ij}(A_2)_{ji}} \quad (i,j\in [d]).
\end{equation}
Then $G\succeq 0$, $G\ge 0$, $G_{jj}=Q_{jj}$, and
\begin{equation}\label{eq:gram-bounds}
 G_{ij}\le\sqrt{Q_{ij}Q_{ji}},\qquad
 G_{ij}\ge 2 \max\{|(B_3)_{ij}|,|(C_3)_{ij}| \} \max\{|(B_2)_{ij}|,|(C_2)_{ij}|\} \quad(i\ne j).
\end{equation}
\end{lemma}
\begin{proof}
The first three assertions $G\succeq 0$, $G_{ij}\geq 0$ for all $i,j\in [d]$, and $G_{jj}=Q_{jj}$, are straightforward.
Let us fix $i\neq j$ and write $m_r:= \max\{|(B_r)_{ij}|,|(C_r)_{ij}| \}$ for simplicity.
Then the Cauchy--Schwarz inequality first gives
\begin{align*}
    Q_{ij}Q_{ji}
    &=\left(\sum_k(A_3)_{ik}(A_2)_{kj}\right)
    \left(\sum_k(A_3)_{jk}(A_2)_{ki}\right)\\
    &\ge \left(\sum_k
    \sqrt{(A_3)_{ik}(A_2)_{ki}} \sqrt{(A_3)_{jk}(A_2)_{kj}}\right)^2 = \left(\sum_k \alpha_{ik}\alpha_{jk}\right)^2 =G_{ij}^2.
\end{align*}
On the other hand, the condition $\Phi_r\in \LocEB_d$ implies $m_r\leq \min(\sqrt{(A_r)_{ii}(A_r)_{jj}},\sqrt{(A_r)_{ij}(A_r)_{ji}})$ for $r=2,3$, and therefore,
\begin{align*}
    G_{ij}&=\sum_k \sqrt{(A_3)_{ik}(A_3)_{jk}(A_2)_{ki}(A_2)_{kj}} \\
    &\geq \sqrt{(A_3)_{ii}(A_3)_{ji}(A_2)_{ii}(A_2)_{ij}} + \sqrt{(A_3)_{ij}(A_3)_{jj}(A_2)_{ji}(A_2)_{jj}}\\
    &\geq 2 \Big(\sqrt{(A_3)_{ii}(A_3)_{jj}}\,\sqrt{(A_3)_{ij}(A_3)_{ji}} \sqrt{(A_2)_{ii}(A_2)_{jj}}\,\sqrt{(A_2)_{ij}(A_2)_{ji}}\,\Big)^{1/2}\\
    &\geq 2 m_3 m_2.
\end{align*}

\end{proof}
}

Now we are ready to state and prove the main result in this section.

\begin{theorem}\label{thm:four}
For arbitrary $d\geq 2$, we have
\begin{equation}\label{eq:four}
 \LocEB_d\circ \LocEB_d \circ \LocEB_d \circ \LocEB_d\subseteq \WEB_d.
\end{equation}
In particular, $\Phi_4 \circ \Phi_3 \circ \Phi_2 \circ \Phi_1$ is entanglement-breaking whenever $\Phi_1,\ldots, \Phi_4\in \LocEB_d$.

\end{theorem}
\begin{proof}
We show that, if we write the composition of $\Phi_r\in \LocEB_d$ ($r\in [4]$) as
    $$\Phi_4\circ \Phi_3\circ \Phi_2\circ \Phi_1= \PhiT{P,U,V}$$
with
$P=A_4 A_3 A_2 A_1$ and if $G$ is as in \eqref{eq:gram}, then
\begin{equation}\label{eq:four-allocation}
 R_{ij}:=\sqrt{(A_4)_{ij}(A_1)_{ji}} \quad (i,j\in [d]),\qquad
 f_{ij}:=4R_{ii}R_{ij}G_{ij} \quad (i\neq j)
\end{equation}
are valid factor width-two allocations for \cref{thm:tcp2}.
Let $p=\diag P$  and
$Q=A_3A_2$. By arguing similarly with
\eqref{eq:population-pairing}, we have for $r_j=R_{ij}$,
\begin{align*}
    p_i =  \sum_{j,k} (A_4)_{ij}Q_{jk} (A_1)_{ki} &= \frac{1}{2}\sum_{j,k} \Big( (A_4)_{ij}Q_{jk}(A_1)_{ki} + (A_4)_{ik} Q_{kj} (A_1)_{ji}\Big)\\
    &\ge \sum_{j,k} R_{ij} R_{ik} \sqrt{Q_{jk}Q_{kj}} \ge r^{\trans}Gr,
\end{align*}
where we applied \cref{lem:gram} in the last inequality. Since $G\succeq0$ and $G=|G|$, \cref{lem:star} yields
    $$p_i\ge4R_{ii}\sum_{j\ne i}R_{ij}G_{ij}=\sum_{j\ne i}f_{ij}.$$
Now as in the proof of \cref{thm:three}, fix $i\neq j$ and abbreviate $b_r:=(B_r)_{ij}$, $c_r:=(C_r)_{ij}$ and $m_r:=\max\{|b_r|,|c_r|\}$ for $r=1,\ldots,4$. Using the DOC composition formulas \eqref{eq:composition}, the off-diagonal entries of the output triple are
\begin{align*}
 U_{ij}&=b_4\beta b_1+b_4\gamma\overline{c_1}+c_4\overline{\gamma}\,b_1+c_4\overline{\beta}\,\overline{c_1},\\
 V_{ij}&=b_4\beta c_1+b_4\gamma \overline{b_1}+c_4\overline{\gamma}\,c_1+c_4\overline{\beta}\,\overline{b_1},
\end{align*}
where $\beta=b_3b_2+c_3\overline c_2$ and
$\gamma=b_3c_2+c_3\overline b_2$. Bounding endpoint entries by
$m_4,m_1$ gives
\begin{align*}
 \max \{|U_{ij}|,|V_{ij}|\} &\le 2m_4m_1(|\beta|+|\gamma|)\\
 &\le 2m_4m_1(|b_3|+|c_3|)(|b_2|+|c_2|)\\
 &\le 8m_4m_3m_2m_1\le 4m_4m_1 G_{ij},
\end{align*}
where we again apply \cref{lem:gram} in the last inequality.
Note that the conditions $\Phi_4, \Phi_1\in \LocEB_d$ give 
$m_4m_1\le R_{ii}R_{jj}$ and
$m_4m_1\le R_{ij}R_{ji}$, and consequently,
\[
 f_{ij}f_{ji}=16R_{ii}R_{jj}R_{ij}R_{ji}G_{ij}^2
 \ge 16(m_4m_1)^2G_{ij}^2\ge \max \{|U_{ij}|,|V_{ij}|\}^2.
\]
Moreover, $\Phi_4\circ\cdots\circ\Phi_1\in\LocEB_d$ by \cref{lem:ld-semigroup}, so $P\ge0$ and $P_{ij}P_{ji}\ge\max\{|U_{ij}|,|V_{ij}|\}^2$ for $i\ne j$. Therefore, the assertion $\Phi_4 \circ \cdots \circ \Phi_1\in \WEB_d$ follows from \cref{thm:tcp2} and \cref{def:qubit-cones}\ref{it:doc-web}.
\end{proof}

The next example shows that four is the smallest universal number of
$\LocEB_d$ factors that guarantees entanglement breaking property.

{
\begin{example}\label{ex:optimality}
For $d\ge 3$, let us consider $W\in \Mreal{d}$ defined as
    $$ W=I_d+\sum_{j=2}^d (\ket{1}\bra{j} + \ket{j}\bra{1}) = 
    \begin{pmatrix}
    1 & \bra{\one_{d-1}} \\  \ket{\one_{d-1}} & I_{d-1}
    \end{pmatrix},
    $$
and let $\Phi_W:=\PhiT{W,W,W}.$ Then the triple $(W,W,W)$ satisfies the conditions \eqref{eq:ld} and therefore $\Phi_W\in \LocEB_d$. We 
verify below that
$\Phi_W^3\notin\CP$. Indeed, after writing $\Phi_W^3 = \PhiT{P,U,V}$ as in \eqref{eq:composition}, we have
    $$P=W^3, \qquad \off{U} = \off{V} =  4\, \off{W} \odot \off{W} \odot \off{W} = 4 \off{W} = \begin{pmatrix}
    0 & 4\bra{\one_{d-1}} \\  4\ket{\one_{d-1}} & 0_{d-1}
    \end{pmatrix},$$
and hence $U =  \dg{W^3} + 4\off{W} = \begin{pmatrix}
3d-2 & 4\bra{\one_{d-1}} \\ 4\ket{\one_{d-1}} & 4I_{d-1}
\end{pmatrix}$. This matrix is not psd: 
    $$(1\,\, -\bra{\one_{d-1}}) U \begin{pmatrix}
        1 \\ -\ket{\one_{d-1}}
    \end{pmatrix} = 2-d <0 \text{ whenever $d\geq 3$},$$
which implies $\Phi_W^3 = \PhiT{P,U,U}\notin \CP$ by \eqref{eq:cp}. On the other hand, $\Phi_W^4\in \WEB_d\subseteq  \EB_d$ as shown in \cref{thm:four}. 
Consequently, four is the optimal universal index for all the following properties of compositions of maps in $\LocEB$:  complete positivity, entanglement breaking, and width-2 EB.

\end{example}

\begin{remark}
The map $\Phi_W$ in \cref{ex:optimality} also satisfies $\Phi_W^2\notin \CP$, which in particular implies that the composition class $\LocEB_d\circ \LocEB_d$ is not contained in $\PPT_d$. Therefore, the four-factor assertion \eqref{eq:four} does not follow directly from \eqref{eq:three-conclusion}, although their underlying proofs are similar.
\end{remark}

}

\section{The TCP hierarchy for two PPT factors}\label{sec:obstructions}

For $1\le k\le d$, let $\WEB_{d,k}$ denote the cone of \emph{width-$k$ entanglement-breaking} DOC maps, that is, of the maps $\PhiT{A,B,C}$ with $(A,B,C)\in\TCP_d^k$. Thus $\WEB_{d,2}=\WEB_d$ and $\WEB_{d,d}=\EB_d$.
We have seen in \cref{cor:three} that every composition of three PPT DOC maps lies in
$\WEB_d$, in every dimension. The natural two-factor analogue asks
whether there is a fixed integer $k$, such that, for all $d$,
$$
 \PPT_d\cpow{2}\subseteq\WEB_{d,k}.
$$
Since $\WEB_{d,k}\subseteq\EB_d$, an affirmative answer would prove the PPT-squared conjecture for DOC maps, which is false: $\PPT_d\cpow{2}\not\subseteq\EB_d$ for every $d\ge22\,950$ \cite[Theorem~A]{gulati2026high}. We therefore ask whether the compositions that \emph{are} entanglement breaking admit separable decompositions that involve a bounded number of coordinates, that is, whether $\PPT_d\cpow{2}\cap\EB_d\subseteq\WEB_{d,k}$ for some $k$ independent of $d$, in the spirit of the width-two certificates obtained for three factors.
This section shows that no such $k$ exists.

We first verify that width two already fails in every dimension $d\geq 3$
(\cref{prop:no-width-two}), so three factors are optimal for the
conclusion of \cref{cor:three}. After introducing the width function
$\wfn$ and the witnesses that detect large factor width
(\cref{subsec:width}), we exclude width three in dimension $56$ by an
explicit, integer-certified construction based on the \emph{Gewirtz
graph} (\cref{thm:no-width-three}), so that $\wfn(d)\ge4$ for $d\ge56$
(\cref{cor:width-four}). The same mechanism, run on high-girth
Ramanujan graphs, removes every dimension-independent bound: for every
$k$ there are two bistochastic PPT channels, neither entanglement
breaking, whose composition is entanglement breaking but lies outside
$\WEB_{d,k}$ (\cref{thm:unbounded-width}); the required width grows at
least like $\log d/\log\log d$ (\cref{cor:width-growth}). Since all
these compositions are entanglement breaking, they concern only
certificates of bounded coordinate width%
; the compositions of \cite{gulati2026high} that are not entanglement breaking require an obstruction to low Schmidt rank instead (see \cref{rem:cex}).

\subsection{Failure of width two in every dimension at least three}

\begin{proposition}\label[proposition]{prop:no-width-two}
For every $d\ge3$,
\begin{equation}\label{eq:no-width-two}
 \PPT_d\cpow{2}\not\subseteq\WEB_d.
\end{equation}
The counterexample may be chosen to have two identical
entanglement-breaking factors, and normalized to a bistochastic channel.
\end{proposition}
\begin{proof}
Let $\Phi_J=\PhiT{J_d,J_d,J_d}$. Its triple is the single atom
$\atom{\ket{\one}}{\ket{\one}}$ (recall the definition of TCP atoms from \cref{def:tcp}), so it is EB and PPT. Its square has triple
\begin{equation}\label{eq:j-square}
 (dJ_d,(d-2)I_d+2J_d,(d-2)I_d+2J_d).
\end{equation}
The max-comparison matrix \eqref{eq:comparison} of this triple is
$(d+2)I_d-2J_d$, whose eigenvalue for the eigenvector $\ket{\one}$ is $2-d<0$.
\Cref{thm:tcp2} therefore excludes width two.
Nevertheless, a TCP decomposition is
$$
 2\atom{\ket{\one}}{\ket{\one}}+(d-2)\sum_i\atom{\ket i}{\ket i}
                 +(d-2)\sum_{i\ne j}\atom{\ket i}{\ket j}.
$$ 
The factor $\Phi_J/d$ is trace preserving and unital by
\cref{prop:ppt}, and its square is a positive scalar multiple of
\eqref{eq:j-square}, so the same width obstruction holds.
\end{proof}

Together with \cref{cor:three}, this shows that the universal
$\WEB_d$ composition length of $\PPT_d$ is exactly three for
$d\ge3$. It makes no claim that the entanglement-breaking (i.e.~$\EB_d$) length is
three; that it is three, at least for $d\ge22\,950$, follows from the different obstruction of \cite{gulati2026high}. In fact, the obstruction in \cref{prop:no-width-two} disappears
at width three: this example has an explicit width-three decomposition.

\begin{proposition}\label[proposition]{prop:j-square-width-three}
The triple \eqref{eq:j-square} belongs to $\TCP_d^3$ for all $d\ge3$.
\end{proposition}
\begin{proof}
The proof follows from the following identity, where the first sum runs
over all $\binom d3$ three-element subsets $S\subseteq[d]$ and $\ket{\one_S}\in\R^d$
denotes the indicator vector of $S$:
\begin{equation*}
 \bigl(dJ_d,(d-2)I_d+2J_d,(d-2)I_d+2J_d\bigr) = 
 \frac{2}{d-2}\sum_{\substack{S\subseteq[d]\\|S|=3}}\atom{\ket{\one_S}}{\ket{\one_S}}
 +\sum_{i=1}^d\atom{\ket i}{\ket i}
 +(d-2)\sum_{\substack{i,j=1\\i\ne j}}^d\atom{\ket i}{\ket j}.
\end{equation*}
We leave the verification of this combinatorial equality to the reader.
\end{proof}

\subsection{The TCP width}\label{subsec:width}

Continuing in the spirit of \cref{prop:no-width-two}, we define for $d\ge2$
\begin{equation}\label{eq:width-function}
 \wfn(d):=\min\{k\in\{1,\ldots,d\}:
 \PPT_d\cpow{2}\cap\EB_d\subseteq\WEB_{d,k}\}.
\end{equation}
Since $\WEB_{d,d}=\EB_d$, the set is nonempty and $\wfn(d)\le d$. We restrict to the compositions that are entanglement breaking: without this restriction, the set would be empty for every $d\ge22\,950$ by \cite[Theorem~A]{gulati2026high}, and lower bounds on the width would carry no information in these dimensions.
In the previous subsection, \cref{prop:no-width-two} shows $\wfn(d)\ge3$ for $d\ge3$; the composition used there is entanglement breaking, since $\Phi_J$ is.

Lower bounds on $\wfn$ will be obtained in
\cref{subsec:fifty-six,subsec:unbounded} with two elementary tools,
which we collect here; they are also used in the rest of this
subsection. First, the coordinate restriction map
\begin{equation}\label{eq:restriction}
 (A,B,C)\longmapsto(\restr{A}{I},\restr{B}{I},\restr{C}{I}),\qquad I\subseteq[d],
\end{equation}
maps $\TCP_d^k$ into $\TCP_{|I|}^{\min\{k,|I|\}}$: restricting both
vectors of an atom \eqref{eq:atom} to $I$ gives again an atom with smaller supports.
Second, the width of a TCP decomposition can be detected from the second and third elements of a triple, by
pairing them with suitable Hermitian witnesses in the cone $\LocPSD_d^k$ of $k$-locally positive semidefinite matrices: by \cref{cor:fw-necessary}, which rests on the duality of \cref{lem:locpsd-dual}, if some $W\in\LocPSD_d^k$ satisfies $\Tr(WB)<0$ or $\Tr(WC)<0$, then $(A,B,C)\notin\TCP_d^k$.

The function $\wfn$ concerns the PPT composition subfamily only, and should be
distinguished from the factor-width hierarchy of $\TCP_d$ itself. The
latter does not stabilize before the ambient dimension, as already
observed in \cite[Remark~3.3]{singh2022ppt}: for every $1\le k<d$,
\begin{equation}\label{eq:strict-hierarchy}
 \TCP_d^k\subsetneq\TCP_d^{k+1},
 \qquad\text{in particular}\qquad
 \TCP_d^k\ne\TCP_d .
\end{equation}
Indeed, choose $S\subseteq[d]$ with $|S|=k+1$ and put $u=\ket{\one_S}$. The
atom $\atom uu=(\proj u, \proj u, \proj u)$ lies in
$\TCP_d^{k+1}$. If it were in $\TCP_d^k$, then
\cref{cor:fw-necessary} would give
$\proj u=\sum_\alpha \proj{z_\alpha}$ with all
$|\supp{z_\alpha}|\le k$. Since $\proj u$ spans an extreme ray of the
PSD cone, every summand is a nonnegative multiple of it:
$\proj{z_\alpha}=\lambda_\alpha\proj u$ with $\lambda_\alpha\ge0$, and
$\lambda_\alpha>0$ for at least one $\alpha$. For such an $\alpha$,
$z_\alpha$ is a nonzero multiple of $u$, so $|\supp{z_\alpha}|=k+1$, a
contradiction.

Using a simple embedding argument, we show next that the function
$\wfn$ is nondecreasing. 

\begin{lemma}\label[lemma]{lem:width-monotone}
For all $2\le d'\le d$, $\wfn(d')\le \wfn(d)$.
\end{lemma}
\begin{proof}
Fix $k\ge1$ with $k<\wfn(d')$; then $k<d'$, since $\wfn(d')\le d'$. By the definition of $\wfn(d')$, there are PPT DOC maps on $\M{d'}$ whose composition triple $(P,U,V)$ lies in $\TCP_{d'}$ but not in $\TCP_{d'}^{k}$.
Embed each factor triple
$(A,B,C)$ as
$$
 \bigl(A\oplus I_{d-d'},\;B\oplus I_{d-d'},\;C\oplus I_{d-d'}\bigr),
$$
acting on the first $d'$ coordinates, completed by the identity
classical channel. It is easy to see that these are Hermitian DOC triples with a common
diagonal, which are PPT by \cref{prop:ppt}; their  composition has triple
$(P\oplus I,U\oplus I,V\oplus I)$${}=\emb_{[d']}\bigl((P,U,V)\bigr)+\sum_{i=d'+1}^{d}\atom{\ket i}{\ket i}$, where $\atom{\ket i}{\ket i}=(\proj i,\proj i,\proj i)$ by \eqref{eq:atom}. Since the zero embedding of a TCP triple is TCP, this triple is TCP, that is, the composition is entanglement breaking. If this triple were in $\TCP_d^k$,
its compression to the first $d'$ coordinates, which is exactly
$(P,U,V)$, would lie in
$\TCP_{d'}^{k}$ by the restriction property
\eqref{eq:restriction}. Hence $\wfn(d)>k$ for every
$k<\wfn(d')$, which is the claim.
\end{proof}

The next two subsections bound $\wfn$ from below.
\Cref{subsec:fifty-six} excludes width three in dimension $56$ by an
explicit construction, so that $\wfn(d)\ge4$ for all $d\ge56$.
\Cref{subsec:unbounded} then shows that $\wfn$ is unbounded, and grows at
least like $\log d/\log\log d$.

\subsection{An explicit obstruction in dimension 56}\label{subsec:fifty-six}

By \cref{prop:no-width-two}, $\wfn(d)\ge3$ for every $d\ge3$, and
\cref{prop:j-square-width-three} shows that the example used there
cannot exclude width three. This subsection improves the lower bound
by one: it excludes factor width three in dimension $56$ using a construction based on 
a remarkable graph: the \emph{Gewirtz graph}, the unique strongly regular (triangle-free) graph with parameters
$(56,10,0,2)$.

The construction $\Phi_2\circ \Phi_1$ has three ingredients:
\begin{enumerate}
    \item one of the factors $\Phi_2$ is constructed from the adjacency matrix $S$ of the Gewirtz graph
    \item the other factor $\Phi_1$ is the entanglement-breaking
map $\PhiT{J,J,J}$
    \item the exclusion of width three is obtained via a witness $H \in \LocPSD_{56}^3$ that is constructed from the same adjacency matrix $S$.
\end{enumerate}

The same three ingredients, in a more
elaborate form, drive the general construction of
\cref{subsec:unbounded}: triangle-freeness is replaced there by large
girth, the witness by a truncated graph-distance kernel, and the
entanglement-breaking factor by a factor that is not entanglement
breaking; the price is a much larger dimension. 

\medskip

We introduce now the main combinatorial object that is behind the construction in this section: a strongly regular graph. Recall that a simple graph is \emph{strongly regular} with parameters $(d,r,\lambda,\mu)$ if it has $d$ vertices, every vertex has exactly $r$ neighbors (i.e.~it is $r$-regular), every two adjacent vertices have exactly $\lambda$ common neighbors, and every two distinct non-adjacent vertices have exactly $\mu$ common neighbors. Let us note that strongly regular graphs have already been used in the context of entanglement theory, e.g.~in \cite[Sec.~7.3]{gulati2025positive}.

By definition, the adjacency matrix $S\in \Mreal{d}$ of a strongly regular graph $G$ with parameters $(d,r,\lambda,\mu)$ satisfies the following properties:
\begin{itemize}
    \item $SJ_d = J_dS = rJ_d$, since $G$ is $r$-regular;
    
    \item $S^2 = rI_d + \lambda S + \mu (\off{J}_d - S) = (r-\mu)I_d+(\lambda-\mu)S+\mu J_d$. This equation follows from considering the number of paths of length 2 between any two vertices.
\end{itemize}
If $G$ is additionally connected, its adjacency matrix $S$ has at most three distinct eigenvalues \cite[Chapter 10.2]{godsil2013algebraic}.
The largest eigenvalue is $r$, the degree of each vertex. This eigenvalue has multiplicity $1$ (if $G$ is connected and $d>1$) and its corresponding eigenvector is the all-ones vector $\ket{\one}$.
The other two eigenvalues, one nonnegative and the other one nonpositive,
are given by the formula:
$$\frac{\lambda-\mu \pm \sqrt{(\lambda-\mu)^2+4(r-\mu)}}{2}.$$

\begin{lemma}\label[lemma]{lem:graph}
The \emph{Gewirtz graph} (or Sims--Gewirtz graph) is the unique strongly regular graph with parameters $(56,10,0,2)$. Its
adjacency matrix $S\in \Mreal{56}$ has the following properties.
\begin{enumerate}[label=\textup{(\roman*)}]
 \item $S$ is a symmetric $56\times56$ zero-one matrix with zero
 diagonal.
 
 \item The graph is $10$-regular: $S\ket{\one}=10\cdot\ket{\one}$.
 
 \item Two adjacent vertices have no common neighbor, and two distinct
 non-adjacent vertices have exactly two common neighbors. In matrix
 form, together with \textup{(ii)},
 \begin{equation}\label{eq:graph-identities}
  S^2=8I_{56}-2S+2J_{56}.
 \end{equation}
 \item The graph is triangle-free ($\lambda=0$).
 \item The spectrum of $S$ is $\{10^{(1)},2^{(35)},(-4)^{(20)}\}$, the
 eigenvalue $10$ having eigenvector $\ket{\one}$; in particular $S+4I_{56}\succeq0$.
 Consequently $\Tr S=0$ and $\Tr S^2=560$.
\end{enumerate}
\end{lemma}

\begin{figure}[htb]
  \centering
  \includegraphics[scale=.5]{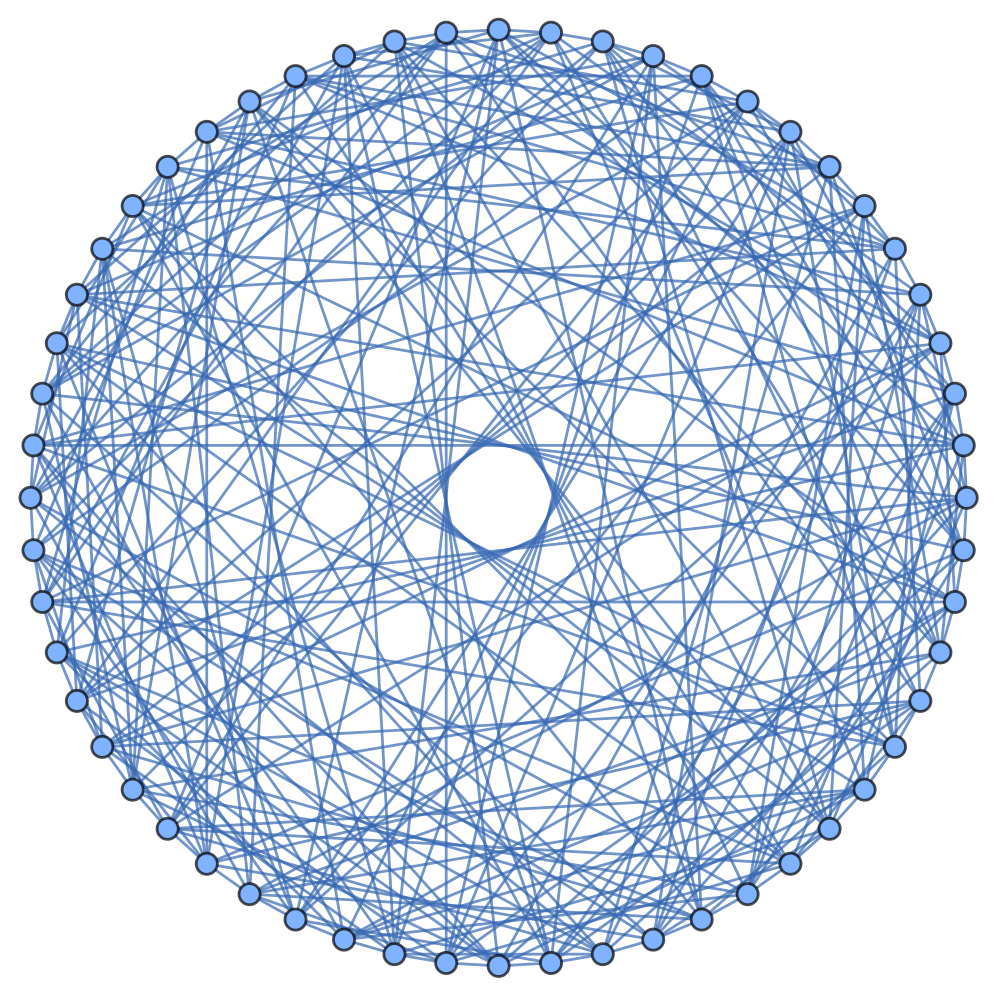}
  \caption{The Gewirtz graph on $56$ vertices is $10$-regular, triangle-free,
  and has exactly two common neighbors for every pair of non-adjacent
  vertices.}
\label{fig:gewirtz}
\end{figure}

These facts are classical; see \cite{gewirtz1969graphs} and
\cite[Sec.~10.20]{brouwer2022strongly}. We display this graph in
\cref{fig:gewirtz}.

The obstruction to factor width three will be detected on the coherence
matrices alone, through \cref{cor:fw-necessary}.

\medskip

We can now state the main result of this subsection, which shows, in particular, that $\wfn(56)\ge4$.

\begin{theorem}\label{thm:no-width-three}
There are PPT DOC maps in dimension $56$ whose composition is entanglement breaking but
does not belong to $\WEB_{56,3}$. In particular,
\begin{equation}\label{eq:no-width-three}
 \PPT_{56}\cpow{2}\not\subseteq\WEB_{56,3}.
\end{equation}
Both factors can be chosen as bistochastic channels.
\end{theorem}
\begin{proof}
Let $S$ be as in \cref{lem:graph}, set $P:=I_{56}+S/4$, and take
the two triples $(J_{56},J_{56},J_{56})$ and $(P,P,P)$.
On $\ket{\one}^\perp$, $S$ has spectrum $\{2,-4\}$; its eigenvalue on $\ket{\one}$ is $10$.
Thus $P\succeq0$, with eigenvalues in $\{7/2,3/2,0\}$.
It is entrywise nonnegative. Both triples are therefore PPT by
\cref{prop:ppt}. 
Every row and column sum of $P$ is $7/2$, so their composition has
triple
\begin{equation}\label{eq:graph-output}
 (P,P,P)\circ (J_{56},J_{56},J_{56}) = \left(\frac72J_{56},F,F\right),\quad \text{ with } \quad 
 F:=\frac72I_{56}+\frac12S.
\end{equation}

We claim that the triple $(7/2 J_{56},F,F)$ is not in $\TCP_{56}^3$. 
To this end, define $H:=I_{56}-S/\sqrt2\in\Msa{56}$.
By \cref{cor:fw-necessary}, it suffices to show that: 
\begin{itemize}
  \item $H\in\LocPSD_{56}^3$
  \item $\Tr(HF)<0$.
\end{itemize}
We first show that every principal submatrix of $H$ of size at most three is PSD, that is, $H \in \LocPSD_{56}^3$.
Indeed, a triangle-free graph on at most three vertices is either empty, an
edge with a possible isolated vertex, or a two-edge path.
By direct computation, one can see that their adjacency matrices have largest eigenvalue $0$, $1$, and
$\sqrt2$, respectively. Thus every principal submatrix $\restr{H}{I}=I_{|I|}-\restr{S}{I}/\sqrt2$ with $|I|\le3$ is PSD. Note that we have made use of the triangle-free property of the graph here: the adjacency matrix of a triangle has largest eigenvalue $2$, which would make the corresponding principal submatrix of $H$ not PSD.

On the other hand, $\Tr S=0$ and $\Tr S^2=560$ give
$$
 \Tr(HF)=196-\frac{280}{\sqrt2}=196-140\sqrt2 \approx -1.99 <0.
$$
Hence $F\notin\PSD_{56}^3$, and \cref{cor:fw-necessary} shows that
$(\frac72J_{56},F,F)\notin\TCP_{56}^3$.

The composition is nevertheless TCP. Indeed, the triple
$(J_{56},J_{56},J_{56})$ is the single atom $\atom{\ket{\one}}{\ket{\one}}$ (as in the
proof of \cref{prop:no-width-two}), so the first factor is entanglement
breaking by \cref{prop:tcp-eb}. Composing an entanglement-breaking map
with a completely positive map yields an entanglement-breaking map, so
the composition is entanglement breaking, and its triple
\eqref{eq:graph-output} is TCP by \cref{prop:tcp-eb}.

For the final claim, all row and column sums of $J_{56}$ and of $P$
equal $56$ and $7/2$, respectively, so $\frac1{56}\PhiT{J_{56},J_{56},J_{56}}$
and $\frac27\PhiT{P,P,P}$ are bistochastic channels by \cref{prop:ppt}.
Their composition is a positive multiple of the composition considered
above, and positive scalars affect neither membership in $\TCP_{56}$
nor in $\TCP_{56}^3$.
\end{proof}

\begin{corollary}\label[corollary]{cor:width-four}
  We have $\wfn(d)\geq 4$ for every $d\geq 56$.
\end{corollary}
\begin{proof}
\Cref{thm:no-width-three} and the inclusions $\WEB_{56,k}\subseteq\WEB_{56,3}$
for $k\le3$ give $\wfn(56)\ge4$, and \cref{lem:width-monotone} gives
$\wfn(d)\ge \wfn(56)$ for every $d\ge56$.
\end{proof}

\begin{remark}
The proof of \cref{thm:no-width-three} uses only three properties of
$S$: it is the adjacency matrix of a triangle-free $r$-regular graph on
$d$ vertices, with smallest eigenvalue $-s<0$. The matrix $P=I+S/s$ is entrywise
nonnegative with row sums $c=1+r/s$. The composition with
$\PhiT{J,J,J}$ has triple $(cJ_d,F,F)$ with $F=cI+(2/s)S$, and the
witness $H=I-S/\sqrt 2$ is PSD on every set of three coordinates.
Since $\Tr S^2=rd$,
$$
 \Tr(HF)=cd-\frac{2}{\sqrt2\,s}\,rd
 =d\Bigl(1-(\sqrt2-1)\,\frac rs\Bigr),
$$
which is negative precisely when
\begin{equation}\label{eq:gewirtz-criterion}
 \frac rs>1+\sqrt 2 \approx 2.414 .
\end{equation}
Thus the construction needs a high degree compared with the most
negative eigenvalue, together with the absence of triangles. 

The Gewirtz graph has $r/s=10/4=2.5$, satisfying the bound in \eqref{eq:gewirtz-criterion}. Besides the complete bipartite graphs,
for which $r/s=1$, only seven triangle-free strongly regular graphs are
known \cite{brouwer2022strongly}, while the complete classification is a famous open question. Their values of $r/s$ are
\begin{center}
\begin{tabular}{lccc}
\toprule
graph & parameters & $r/s$ & \eqref{eq:gewirtz-criterion}\\
\midrule
pentagon & $(5,2,0,1)$ & $1.24$ & no\\
Petersen & $(10,3,0,1)$ & $1.5$ & no\\
Clebsch & $(16,5,0,2)$ & $1.67$ & no\\
Hoffman--Singleton & $(50,7,0,1)$ & $2.33$ & no\\
Gewirtz & $(56,10,0,2)$ & $2.5$ & yes\\
$M_{22}$ graph & $(77,16,0,4)$ & $2.67$ & yes\\
Higman--Sims & $(100,22,0,6)$ & $2.75$ & yes\\
\bottomrule
\end{tabular}
\end{center}
The Gewirtz graph is therefore the smallest known triangle-free
strongly regular graph to which this construction applies. However, strong regularity is not required in the construction. Any triangle-free regular graph satisfying
\eqref{eq:gewirtz-criterion} on fewer than $56$ vertices would lower the
dimension in \cref{thm:no-width-three}.
\end{remark}

\subsection{The unbounded-width theorem}\label{subsec:unbounded}
\Cref{prop:no-width-two} and \cref{cor:width-four} give $\wfn(d)\ge3$
for $d\ge3$ and $\wfn(d)\ge4$ for $d\ge56$. The following main result of this
section removes every dimension-independent width bound, even for
compositions that are entanglement breaking, and even for bistochastic
channels with positive definite coherence matrices, neither of which is
entanglement breaking. As in \cref{subsec:fifty-six}, large factor
width is detected on the second slot of the composition through
\cref{cor:fw-necessary}. The new difficulty is to produce, for every
$k$, a witness in $\LocPSD_d^k$ pairing negatively with that slot:
triangle-freeness, which sufficed for $k=3$, must be replaced by a
large girth condition.

We now state the two main results of this subsection.

\begin{theorem}\label{thm:unbounded-width}
For every integer $k\ge1$ there are a dimension $d>k$ and bistochastic
PPT DOC channels $\Phi_1,\Phi_2$ with
\begin{equation}\label{eq:unbounded-width}
 \Phi_1,\Phi_2\notin\EB_d,\qquad
 \Phi_2\circ\Phi_1\in\EB_d\setminus\WEB_{d,k} .
\end{equation}
In particular $\wfn(d)>k$, so
no integer independent of the dimension bounds the TCP factor width of
the two-factor PPT DOC compositions that are entanglement breaking.
\end{theorem}

We can actually make the lower bound on $\wfn(d)$ explicit in terms of $d$.

\begin{corollary}\label[corollary]{cor:width-growth}
There is a constant $c>0$ such that, for every sufficiently large $d$,
\begin{equation}\label{eq:width-growth}
 \wfn(d)\ \ge\ c\,\frac{\log d}{\log\log d}.
\end{equation}
\end{corollary}

The proofs combine three independent ingredients: 
\begin{itemize}
  \item a separability
  certificate without any width restriction
  (\cref{subsec:core})
  \item matrices that are PSD on every set of at most
  $k$ coordinates, built from graphs without short cycles
  (\cref{subsec:witness})
  \item regular graphs of arbitrarily large girth
  whose adjacency spectrum is lower bounded (\cref{subsec:lps}).
\end{itemize}
These ingredients are assembled in \cref{subsec:channels,subsec:proof-main}. They are the
general counterparts of the three ingredients of \cref{subsec:fifty-six}:
the Gewirtz graph is replaced by a regular graph of large girth, the
witness $I-S/\sqrt2$ by the truncated graph-distance kernel of
\cref{lem:tree-witness}, and the entanglement-breaking factor
$\PhiT{J,J,J}$ by a factor that is not entanglement breaking, which
makes it necessary to certify separability of the composition
separately (\cref{lem:psd-core}). The dimensions produced this way are
enormous already for $k=3$ (\cref{rem:size}).

\subsubsection{A separability certificate without support restriction}\label{subsec:core}

The examples we discuss in this section have compositions that are entanglement breaking, but for which no TCP certificate of bounded width exists. The next sufficient separability criterion will be used later to certify that the composition $\Phi_2 \circ \Phi_1 \in \EB$. We state it as a lemma as it might be of independent interest. 

\begin{lemma}\label[lemma]{lem:psd-core}
Let $P\ge0$ entrywise with $p=\diag P$, and let $U\in\Msa{d}$ with $\diag U=p$. Suppose there are entrywise positive vectors
$u,v\in\R^d$ with
\begin{equation}\label{eq:core-hypotheses}
\ket u \bra v\le P\quad\text{entrywise},
 \qquad
 H:=\Diag(u\odot v)+\off{U}\succeq0 .
\end{equation}
Then $(P,U,U)\in\TCP_d$.
\end{lemma}
\begin{proof}
Fix a finite Gram decomposition $H=\sum_\ell \proj{z_\ell}$, and consider the phase function $\ph(w)=w/|w|$ for
$w\ne0$, $\ph(0)=1$. Define $x_\ell$ and $y_\ell$ by
$$
 (x_\ell)_i:=\Bigl(\frac{u_i}{v_i}\Bigr)^{1/4}\ph((z_\ell)_i)
            \sqrt{|(z_\ell)_i|},
 \qquad
 (y_\ell)_i:=\Bigl(\frac{v_i}{u_i}\Bigr)^{1/4}\sqrt{|(z_\ell)_i|}.
$$
Since $y_\ell$ is entrywise nonnegative,
$x_\ell\odot y_\ell=x_\ell\odot\overline{y_\ell}=z_\ell$, so both
the second and third slots of $\sum_\ell\atom{x_\ell}{y_\ell}$ equal
$\sum_\ell \proj{z_\ell}=H$. The first slot of this atom sum reads
$$
 Q_{ij}=\sum_\ell|(x_\ell)_i|^2|(y_\ell)_j|^2
 =\sqrt{\frac{u_i}{v_i}}\sqrt{\frac{v_j}{u_j}}
  \sum_\ell|(z_\ell)_i|\,|(z_\ell)_j|
 \le\sqrt{\frac{u_i}{v_i}}\sqrt{\frac{v_j}{u_j}}\,
   \sqrt{H_{ii}H_{jj}}
 =u_iv_j,
$$
by the Cauchy--Schwarz inequality and $H_{ii}=u_iv_i$. On the diagonal
we have an equality, $Q_{ii}=u_iv_i$. By the first hypothesis
in \eqref{eq:core-hypotheses}, $L:=P-Q\ge0$ entrywise, with
$\diag L=p-u\odot v$. Therefore, we can conclude:
$$
 (P,U,U)=\sum_\ell\atom{x_\ell}{y_\ell}
         +\sum_{i,j}\atom{\sqrt{L_{ij}}\,\ket{i}}{\ket{j}}.
$$
\end{proof}

For example, $u=c\ket{\one}$ and $v=\ket{\one}$ shows that $(cJ_d,H,H)\in\TCP_d$ whenever
$H\succeq0$ has constant diagonal $c$ (a fact which was already noted in \cite[Proposition 3.7]{singh2021diagonal}). This also recovers the TCP property
of the composition \eqref{eq:graph-output} in \cref{thm:no-width-three},
since $F\succeq\frac32I_{56}$ by \cref{lem:graph}; there, it also
followed from the fact that one of the factors is entanglement breaking,
an argument which is not available for the factors constructed below.

\subsubsection{Locally positive witnesses from graphs without short cycles}\label{subsec:witness}

We arrive now at the technical core of the argument, the construction of 
a locally PSD matrix from graphs without short cycles. 
Let us start by reviewing standard graph vocabulary \cite{godsil2013algebraic}: all graphs are finite and simple;
$\dist_G(i,j)$ denotes the minimal number of edges of a path joining vertices
$i$ and $j$, infinite when none exists; the \emph{girth} of $G$ is the minimal
number of edges of a cycle in $G$; a \emph{forest} is a graph without cycles,
in which any two connected vertices are joined by a unique simple path.
The next lemma turns a graph without short cycles into a matrix that
pairs nonnegatively with $\PSD_d^k$ while correlating negatively with
the adjacency matrix. Note that the result concerns matrix factor width only.

\begin{lemma}\label[lemma]{lem:tree-witness}
There is an absolute constant $\gamma>0$, determined in the proof (one can
take $\gamma=146$), such that the following holds.
Fix an integer $k\ge2$, set $\alpha=4/5$, and let $R\ge1$ be an integer with
\begin{equation}\label{eq:witness-radius}
 (k-1)\,\alpha^{R+1}\le\frac1{\gamma}\,.
\end{equation}
Let $G$ be a graph on $[d]$ with maximum degree at most $18$ and girth
larger than $kR$, and define the symmetric matrix
\begin{equation}\label{eq:witness}
 W_{ij}=
 \begin{cases}
  (-\alpha)^{\dist_G(i,j)},&\dist_G(i,j)\le R,\\
  0,&\dist_G(i,j)>R .
 \end{cases}
\end{equation}
Then $W_{ii}=1$ and $\restr{W}{S}\succeq I_{|S|}/\gamma$ for every $S\subseteq[d]$ with
$|S|\le k$. In particular, $W\in\LocPSD_d^k$.
\end{lemma}
\begin{proof}
We only need to show that for all $S\subseteq[d]$ with $|S|\le k$, we have $\restr{W}{S}\succeq I/\gamma$. Fix such an $S$ and let $m:=|S| \leq k$.

The first step of the proof is the construction of a forest $F$ on the vertex set $S$ that preserves distances in $G$ between selected vertices at distance at most $R$.
Form an auxiliary graph on $S$ by joining two selected vertices when
their distance in $G$ is at most $R$. In each connected component of
the auxiliary graph choose a spanning tree, and replace each of its
edges by one shortest path of $G$ between its endpoints. Let $F$ be the
subgraph of $G$ formed by the union of all these paths, together with
the auxiliary-isolated selected vertices. The
spanning trees have at most $m-1$ edges in total and each path has at most $R$ edges, so $F$
has at most $(m-1)R$ edges. A cycle of $F$ would be a cycle of $G$ with
at most $(m-1)R<\girth(G)$ edges; hence $F$ is a forest. By
construction, selected vertices at distance at most $R$ in $G$ lie in
the same component of $F$.

We now claim that every shortest path in $G$ between selected vertices at distance at most $R$ is contained in $F$.
Let $a,b\in S$ with $\dist_G(a,b)\le R$, and let $\pi$ be a shortest
path of $G$ from $a$ to $b$. The union $F\cup\pi$ has at most
$(m-1)R+R\le kR<\girth(G)$ edges, so it is a forest as well. Both $\pi$
and the path of $F$ joining $a$ to $b$ are simple paths from $a$ to $b$
inside the forest $F\cup\pi$, hence they coincide. Therefore
$\pi\subseteq F$ and $\dist_F(a,b)=\dist_G(a,b)$; the inequality
$\dist_F\ge\dist_G$ is automatic since $F\subseteq G$.

On the vertex set of $F$ define
$$
 K_{ab}=\begin{cases}
 (-\alpha)^{\dist_F(a,b)},&a,b\text{ in the same component of }F,\\
 0,&\text{otherwise},
 \end{cases}
$$
and let $M$ be the symmetric matrix with entries
\[
 M_{ab}=\begin{cases}
 \dfrac{1+(\deg_F(a)-1)\alpha^2}{1-\alpha^2},&a=b,\\[1.5ex]
 \dfrac{\alpha}{1-\alpha^2},&a\sim_F b,\\[1.5ex]
 0,&\text{otherwise},
 \end{cases}
\]
where $\deg_F$ denotes the degree in $F$ and
$\sim_F$ adjacency in $F$. For a tree $T$ with adjacency matrix $A_T$ and
diagonal degree matrix $\Delta_T$, and for $q\neq\pm1$, the exponential
distance matrix $(q^{\dist_T(a,b)})_{a,b}$ is invertible, with inverse
$(1-q^2)^{-1}\bigl(I-qA_T+q^2(\Delta_T-I)\bigr)$ \cite[Proposition~3.3]{bapat2006qanalogue}.
Since $K$ is block diagonal along the components of $F$, applying this with
$q=-\alpha$ to each component gives $KM=I$. 

By the Gershgorin bound for the symmetric matrix $M$, with
$\alpha:=4/5$ and $\deg_F(a)\le18$,
\begin{align*}
 \lammax(K^{-1}) &\le\max_a\Bigl(M_{aa}+\deg_F(a)\frac{\alpha}{1-\alpha^2}\Bigr)\\
 &=\max_a\frac{1+(\deg_F(a)-1)\alpha^2+\deg_F(a)\,\alpha}{1-\alpha^2}\\
 &=\max_a\bigl(1+4\deg_F(a)\bigr)\le73 .
\end{align*}
Hence $K\succeq I/73$, and the bound passes to the principal submatrix
$\restr{K}{S}$.

Set now $E:=\restr{W}{S}-\restr{K}{S}$. Clearly, $E_{aa} = 0$ for all $a$. If $a\ne b$ are selected vertices
with $\dist_G(a,b)\le R$, we have
$K_{ab}=(-\alpha)^{\dist_F(a,b)}=(-\alpha)^{\dist_G(a,b)}=W_{ab}$ and thus $E_{ab} = 0$. If
$\dist_G(a,b)>R$, then $W_{ab}=0$, while $K_{ab}$ is either zero or of
modulus $\alpha^{\dist_F(a,b)}\le\alpha^{R+1}$, since
$\dist_F\ge\dist_G$. Each row of $E$ thus contains at most $m-1$ non-zero
entries, each of modulus at most $\alpha^{R+1}$, so
$\norm{E}\le(m-1)\alpha^{R+1}\le(k-1)\alpha^{R+1}\le1/\gamma$ by
\eqref{eq:witness-radius}. Therefore
$$
 \restr{W}{S}=\restr{K}{S}+E\succeq\Bigl(\frac1{73}-\frac1{\gamma}\Bigr)I=\frac{I}{\gamma},
$$
where we have chosen $\gamma:=146$.
\end{proof}

Note that the witness $H=I_{56}-S/\sqrt2$ used in the proof of
\cref{thm:no-width-three} is the instance $(\alpha,R)=(1/\sqrt2,1)$ of
\eqref{eq:witness}, with $k=3$. These parameters lie outside
the scope of \eqref{eq:witness-radius}, and there they are compensated
by a direct eigenvalue argument which only requires the graph to be
triangle-free, instead of having girth larger than $kR$.

\begin{remark}
  Kernels of the form \eqref{eq:witness} are classical in the study of
lift-and-project hierarchies for \MaxCut. For $\mu\in(0,1)$, the
distance $\rho_\mu(u,v)=\frac12\bigl(1-(-(1-\mu))^{\dist_G(u,v)}\bigr)$, whose
associated kernel $1-2\rho_\mu$ is the untruncated version of
\eqref{eq:witness} with $\alpha=1-\mu$, was used on sparse, locally tree-like
graphs in \cite{delavega2007linear,schoenebeck2007tight}. The connecting subgraph used in the first step of
the proof above is a variant of their \emph{closure} of a vertex set, the union
of the shortest paths between its nearby elements
\cite{charikar2009integrality}. 
\end{remark}

\subsubsection{High-girth regular graphs}\label{subsec:lps}

\Cref{lem:tree-witness} requires graphs with girth larger than $kR$, with $R$ tied
to $k$ by \eqref{eq:witness-radius}, so the construction needs
bounded-degree graphs of arbitrarily large girth. Two further
properties are needed: regularity, which makes the graph channel below
bistochastic, and a spectral bound keeping the adjacency matrix above
$-9I$. The celebrated \emph{nonbipartite Ramanujan graphs} of Lubotzky, Phillips, and
Sarnak provide all three at once.

\begin{proposition}[{\cite{lubotzky1988ramanujan}}]\label[proposition]{prop:lps}
Let $q>17$ be a prime with $q\equiv1\pmod4$ for which $17$ is a
quadratic residue modulo $q$. There is a finite, simple, connected,
nonbipartite, $18$-regular graph $\LPS{17}{q}$ on $d=q(q^2-1)/2$ vertices
whose girth is at least $2\log_{17}q$ and whose adjacency matrix $S$
satisfies
\begin{equation}\label{eq:lps}
 S\ket{\one}=18\,\ket{\one},\qquad S_{ii}=0,\qquad S_{ij}\in\{0,1\},\qquad
 \lammin(S)\ge-2\sqrt{17}>-9 .
\end{equation}
\end{proposition}

These are the Cayley graphs $\LPS{p}{q}$ of the projective special linear
group $\PSL(2,q)$ constructed in \cite{lubotzky1988ramanujan}
for the prime $p=17$; see \cite{davidoff2003elementary} for a complete
exposition and \cite{dahan2014regular} for the girth bounds. Recall that
for an odd prime $q$ and an integer $p$ not divisible by $q$, the
\emph{Legendre symbol} $\legendre{p}{q}$ equals $1$ if $p$ is a
quadratic residue modulo $q$, that is, if $x^2\equiv p\pmod q$ has a
solution $x\in\mathbb{Z}$, and equals $-1$ otherwise; by Euler's criterion,
$\legendre{p}{q}\equiv p^{(q-1)/2}\pmod q$. Thus the hypothesis of
\cref{prop:lps} is precisely $\legendre{17}{q}=1$. When the
Legendre symbol $\legendre{p}{q}$ equals $1$, the graph is
nonbipartite with $q(q^2-1)/2$ vertices and girth at least $2\log_pq$;
the Ramanujan property bounds every eigenvalue other than the degree by
$2\sqrt p$ in modulus, and for a connected nonbipartite graph the
degree is the only trivial eigenvalue. 

Infinitely many admissible primes exist: by quadratic reciprocity,
$\legendre{17}{q}=\legendre{q}{17}$, so admissibility only
constrains $q$ modulo $68$, and the constraint is satisfiable, for
example by $q\equiv13\pmod{68}$. By the prime number theorem in
arithmetic progressions, every interval $[y/2,y]$ contains such a prime
for all sufficiently large $y$. This density is what converts
\cref{thm:unbounded-width} into the bound \eqref{eq:width-growth} at
every large dimension.

\subsubsection{Two bistochastic channels that are not entanglement breaking}\label{subsec:channels}

Fix $k\ge2$, let $R$ be the smallest integer satisfying
\eqref{eq:witness-radius} with $\gamma=146$, and choose a graph from \cref{prop:lps} with
girth larger than $kR$, adjacency matrix $S$, and $d$ vertices. Since
the graph contains cycles, $d\ge\girth>kR\ge k$. Note also that
\eqref{eq:witness-radius} forces $R\ge22$, so the girth exceeds $44$
and the graph is in particular triangle-free. Define
\begin{equation}\label{eq:graph-factor}
 A:=I_d+\tfrac19S ,
\end{equation}
a matrix that is entrywise nonnegative, positive definite by
\eqref{eq:lps}, and has all row and column sums equal to $3$.

Let $\tau>1$ and $0<\varepsilon \le 1$ be two constants that will be
determined later. Let $T$
be the permutation matrix of one directed cycle through all $d$
coordinates (unrelated to the graph $S$), and set
\begin{equation}\label{eq:reciprocal-factor}
 R_\tau:=J_d+(\tau-1)T+(\tau^{-1}-1)T^{\trans},
 \qquad
 G_\varepsilon:=(1-\varepsilon)J_d+\varepsilon I_d,
 \qquad
 r_d:=d-2+\tau+\tau^{-1}.
\end{equation}
Since $d\ge3$, the matrices $T$ and $T^{\trans}$ have disjoint supports,
both off the diagonal. Thus $R_\tau$ has unit diagonal, entries $\tau$
along the cycle, $\tau^{-1}$ against it, and $1$ elsewhere; all its row
and column sums equal $r_d$, and we have, for all $i \ne j$,
\begin{equation}\label{eq:reciprocal-saturation}
 (R_\tau)_{ij}(R_\tau)_{ji}=1.
\end{equation}
The two factors are
\begin{equation}\label{eq:two-channels}
 \Phi_1=\frac1{r_d}\,\PhiT{R_\tau,G_\varepsilon,G_\varepsilon},
 \qquad
 \Phi_2=\frac13\,\PhiT{A,A,A}\,.
\end{equation}
For $\tau=1$ and $\varepsilon=0$, all three slots of the cycle factor
would equal $J_d$, and $\PhiT{J_d,J_d,J_d}$ is entanglement breaking.
The reciprocal perturbation $\tau\ne1$ is what will make $\Phi_1$
entangled (\cref{prop:factors-not-eb}). We shall see that
$\tau$ must be close to $1$, and $\varepsilon$ small compared with
$\tau-1$.

\begin{proposition}\label[proposition]{prop:two-channels}
For every $\tau>1$ and $0<\varepsilon\le1$, both maps in
\eqref{eq:two-channels} are bistochastic PPT DOC channels, and the
matrices $G_\varepsilon$ and $A$ are positive definite.
The triple of the unnormalized composition
$\PhiT{A,A,A}\circ\PhiT{R_\tau,G_\varepsilon,G_\varepsilon}$ is
\begin{equation}\label{eq:width-output}
 (P,U,U),\qquad P=AR_\tau,\qquad
 U=\Diag(p)+\frac{2(1-\varepsilon)}9\,S,\qquad p=\diag P ,
\end{equation}
with the entrywise bounds
\begin{equation}\label{eq:width-popbounds}
 \frac3\tau\,J_d\ \le\ P\ \le\ 3\tau\,J_d\,.
\end{equation}
\end{proposition}
\begin{proof}
By \cref{prop:ppt}, a real DOC triple of the form $(A',B,B)$ defines a
PPT map if and only if $A'\ge0$ entrywise, $B\succeq0$, and
$A'_{ij}A'_{ji}\ge B_{ij}^2$ for $i\ne j$; the map is bistochastic if
and only if all row and column sums of $A'$ equal $1$.

\emph{The cycle factor.} Both $R_\tau$ and $G_\varepsilon$ have unit
diagonal, so $(R_\tau,G_\varepsilon,G_\varepsilon)$ is a real DOC
triple, and $R_\tau\ge0$ entrywise. The matrix $G_\varepsilon$ has the
eigenvalue $\varepsilon+(1-\varepsilon)d$ on $\ket{\one}$ and the eigenvalue
$\varepsilon$ on $\ket{\one}^\perp$, both positive since
$0<\varepsilon\le1$; hence $G_\varepsilon\succ0$. For $i\ne j$,
\eqref{eq:reciprocal-saturation} gives
$(R_\tau)_{ij}(R_\tau)_{ji}=1\ge(1-\varepsilon)^2
=(G_\varepsilon)_{ij}^2$. Hence $\PhiT{R_\tau,G_\varepsilon,G_\varepsilon}$
is PPT, and, all row and column sums of $R_\tau$ being equal to $r_d$,
the map $\Phi_1$ is bistochastic.

\emph{The graph factor.} The triple $(A,A,A)$ satisfies $A\ge0$
entrywise, $A_{ij}A_{ji}=A_{ij}^2$ by symmetry, and
$A\succeq(1-2\sqrt{17}/9)I_d\succ0$ by \eqref{eq:lps}; all row and
column sums of $A$ equal $1+18/9=3$. Hence $\Phi_2$ is a bistochastic
PPT DOC channel.

\emph{The composition.} Formula \eqref{eq:composition} gives
$P=AR_\tau$ and, for $i\ne j$,
$$
 U_{ij}=A_{ij}(G_\varepsilon)_{ij}
        +A_{ij}\overline{(G_\varepsilon)_{ij}}
 =2(1-\varepsilon)A_{ij}=\frac{2(1-\varepsilon)}9\,S_{ij}=V_{ij},
$$
all matrices being real, with the common diagonal
$\diag U=\diag V=\diag P=p$. Finally, since $A\ge0$ with $A\ket{\one}=3\ket{\one}$
and $\tau^{-1}\le(R_\tau)_{mj}\le\tau$ for all $m,j$,
$$
 \frac3\tau=\sum_mA_{im}\,\tau^{-1}
 \ \le\ P_{ij}=\sum_mA_{im}(R_\tau)_{mj}
 \ \le\ \sum_mA_{im}\,\tau=3\tau .
$$
\end{proof}

To show that the cycle factor $\Phi_1$ is not entanglement breaking, we
shall use the \emph{realignment criterion}
\cite{chen2003matrix,rudolph2005further} to prove that the Choi matrix
of a compression of $\Phi_1$ is entangled. For
$X\in\M m\otimes\M m$ write $X_{(i,j),(k,l)}=\bra{ij}X\ket{kl}$, define
the realignment map $\realign$ by
$\realign(X)_{(i,k),(j,l)}:=X_{(i,j),(k,l)}$, and let $\tnorm{\cdot}$
denote the trace norm. The criterion states that every separable $X$
satisfies $\tnorm{\realign(X)}\le\Tr X$. For DOC Choi matrices it
becomes an explicit condition on the triple, which is
\cite[Lemma~2.10(5)]{singh2021diagonal}.

\begin{lemma}\label[lemma]{lem:realignment}
Let $(A,B,C)$ be a Hermiticity-preserving DOC triple. Then
\begin{equation}\label{eq:realign-doc}
 \bigl\|\realign\bigl(\ChoiT{A,B,C}\bigr)\bigr\|_1
 =\tnorm{A}+2\sum_{i<j}\max\bigl\{|B_{ij}|,|C_{ij}|\bigr\},
 \qquad
 \Tr \ChoiT{A,B,C}=\sum_{i,j}A_{ij}.
\end{equation}
Consequently, if $\PhiT{A,B,C}$ is entanglement breaking, equivalently
$(A,B,C)\in\TCP_d$, then
\begin{equation}\label{eq:realign-tcp}
 \tnorm{A}+2\sum_{i<j}\max\bigl\{|B_{ij}|,|C_{ij}|\bigr\}
 \ \le\ \sum_{i,j}A_{ij}.
\end{equation}
\end{lemma}

\begin{proposition}\label[proposition]{prop:factors-not-eb}
The channel $\Phi_2$ in
\eqref{eq:two-channels} is not entanglement breaking. If moreover
\begin{equation}\label{eq:not-eb-condition}
 \tau>1, \quad 0<\varepsilon\le1, \quad \text{and} \quad 6\varepsilon\ \le\ 1-\tau^{-1},
\end{equation}
then $\Phi_1$ is not entanglement breaking either.
\end{proposition}
\begin{proof}
Since positive scalars do not affect the EB property, we shall use
the unnormalized triples.

\emph{The cycle factor $\Phi_1$.} Choose three coordinates whose only
cycle adjacency is one directed edge of the cycle; this is possible
since $d\ge5$. After relabeling, the compression of
$(R_\tau,G_\varepsilon,G_\varepsilon)$ to these coordinates is
$(R_0,G_3,G_3)$ with
$$
 R_0=\begin{pmatrix}1&\tau&1\\\tau^{-1}&1&1\\1&1&1\end{pmatrix},
 \qquad
 G_3=(1-\varepsilon)J_3+\varepsilon I_3 .
$$
If $\Phi_1$ were EB, its triple would be TCP by \cref{prop:tcp-eb}, and
the compression $(R_0,G_3,G_3)$ would be TCP by the restriction
property \eqref{eq:restriction}. Since $|(G_3)_{ij}|=1-\varepsilon$ for
$i\ne j$ and $\sum_{i,j}(R_0)_{ij}=7+\tau+\tau^{-1}$, the realignment
condition \eqref{eq:realign-tcp} of \cref{lem:realignment} would give
\begin{equation}\label{eq:realign-R0}
 \tnorm{R_0}+6(1-\varepsilon)\ \le\ 7+\tau+\tau^{-1}.
\end{equation}
We now show that $\tnorm{R_0}>2+\tau$, so that \eqref{eq:realign-R0} fails.

Let $\Pi$ be the permutation matrix exchanging the first two
coordinates, and consider the symmetric matrix
$$
 M:=R_0\Pi
 =\begin{pmatrix}\tau&1&1\\1&\tau^{-1}&1\\1&1&1\end{pmatrix}
 =J_3+\Diag\bigl(\tau-1,\tau^{-1}-1,0\bigr).
$$
As $\Pi$ is orthogonal, $R_0$ and $M$ have the same singular values,
namely the moduli of the eigenvalues $\lambda_1\le\lambda_2\le\lambda_3$
of $M$. Hence
\begin{equation}\label{eq:R0-trace-norm}
 \tnorm{R_0}=|\lambda_1|+|\lambda_2|+|\lambda_3|
 \ \ge\ -\lambda_1+\lambda_2+\lambda_3
 =\Tr M-2\lambda_1=1+\tau+\tau^{-1}-2\lambda_1 .
\end{equation}
To bound $\lambda_1$ from above, take the unit vector
$\ket{u}:=(\ket{2}-\ket{3})/\sqrt2$. Since $\braket{\one}{u}=0$, we have $J_3u=0$, so
$$
 M\ket{u}=\frac{\tau^{-1}-1}{\sqrt2}\,\ket{2},
 \qquad
 \bra uM\ket u=\frac{\tau^{-1}-1}2 .
$$
By the Rayleigh--Ritz principle, $\lambda_1\le\bra uM\ket u$, with
equality only if $u$ is an eigenvector of $M$. This is not the case:
$M\ket{u}$ is a nonzero multiple of $\ket{2}$ because $\tau\ne1$, whereas $u$ has a
nonzero third coordinate. Therefore $\lambda_1<(\tau^{-1}-1)/2$, that
is, $-2\lambda_1>1-\tau^{-1}$, and \eqref{eq:R0-trace-norm} yields
$$
 \tnorm{R_0}\ >\ 1+\tau+\tau^{-1}+1-\tau^{-1}=2+\tau .
$$
Inserting this into \eqref{eq:realign-R0} gives
$2+\tau+6(1-\varepsilon)<7+\tau+\tau^{-1}$, that is,
$1-\tau^{-1}<6\varepsilon$, which contradicts \eqref{eq:not-eb-condition}.
Hence $\Phi_1\notin\EB$.

\medskip

\emph{The graph factor $\Phi_2$.} Suppose that
$(A,A,A)=\sum_\ell\atom{x_\ell}{y_\ell}$ were TCP, and set
$z_\ell=x_\ell\odot y_\ell$, $w_\ell=|z_\ell|$. For $i\ne j$, the
second-slot and population identities of \eqref{eq:atom} give
\[
 A_{ij}=\Bigl|\sum_\ell z_{\ell i}\overline{z_{\ell j}}\Bigr|
 \le\sum_\ell w_{\ell i}w_{\ell j}
 =\sum_\ell\bigl(|x_{\ell i}||y_{\ell j}|\bigr)
           \bigl(|y_{\ell i}||x_{\ell j}|\bigr)
 \le\sqrt{A_{ij}A_{ji}}=A_{ij},
\]
using the Cauchy--Schwarz inequality in $\ell$ and the symmetry of
$A$. Hence $\sum_\ell w_{\ell i}w_{\ell j}=A_{ij}$ for $i\ne j$, and
the common diagonal gives $\sum_\ell w_{\ell i}^2=A_{ii}=1$, so
$A=\sum_\ell w_\ell w_\ell^{\trans}$ with $w_\ell\ge0$ entrywise. If
some $w_\ell$ had two support coordinates $i\ne j$ with $S_{ij}=0$,
then $A_{ij}\ge w_{\ell i}w_{\ell j}>0$, contradicting $A_{ij}=0$. So
every support induces a clique of the graph; the graph is triangle
free, so $|\supp{w_\ell}|\le2$ and
$\braket{\one}{w_\ell}^2\le2\norm{w_\ell}^2$. Then
\[
 3d=\bra{\one}A\ket{\one}=\sum_\ell \braket{\one}{w_\ell}^2
 \le2\sum_\ell\norm{w_\ell}^2=2\Tr A=2d,
\]
a contradiction. Hence $\Phi_2\notin\EB$.

\end{proof}

\subsubsection{Proof of the unbounded-width theorem}\label{subsec:proof-main}

\begin{proof}[Proof of \cref{thm:unbounded-width}]
Since $\TCP_d^1\subseteq\TCP_d^2$, a counterexample for $k=2$ also
serves for $k=1$, so assume $k\ge2$. Fix the channels of
\cref{subsec:channels}, with parameters $\tau>1$ and
$0<\varepsilon\le1$ still to be chosen; there $d>k$. Positive scalars
affect none of the memberships below, so we work with the unnormalized
composition triple \eqref{eq:width-output} and conclude for
$\Phi_2\circ\Phi_1=\frac1{3r_d}\,\PhiT{P,U,U}$ at the end.

\emph{Step 1: the composition is TCP, provided that}
\begin{equation}\label{eq:tcp-condition}
 2\tau(1-\varepsilon)\ \le\ 3 .
\end{equation}

Apply \cref{lem:psd-core} with $u=\frac3\tau\ket{\one}$ and $v=\ket{\one}$. The
core matrix is
$$
 H_0=\Diag(u\odot v)+\off{U}
 =\frac3\tau\,I_d+\frac{2(1-\varepsilon)}9\,S
 \ \succeq\ \Bigl(\frac3\tau-2(1-\varepsilon)\Bigr)I_d
 \ \succeq\ 0 ,
$$
by $\lammin(S)\ge-9$ from \eqref{eq:lps}, which is where
nonbipartiteness enters, and by \eqref{eq:tcp-condition}. Moreover
$uv^{\trans}=\frac3\tau J_d\le P$ entrywise by
\eqref{eq:width-popbounds}, and $\diag U=p=\diag P$. Hence
$(P,U,U)\in\TCP_d$, and $\Phi_2\circ\Phi_1$ is entanglement breaking
by \cref{prop:tcp-eb}.

\emph{Step 2: the matrix $U$ has factor width larger than $k$,
provided that}
\begin{equation}\label{eq:width-condition}
 15\tau+16\varepsilon\ <\ 16 .
\end{equation}
The graph has maximum degree $18$ and girth larger than $kR$, and $R$
satisfies \eqref{eq:witness-radius}, so \cref{lem:tree-witness}
provides the witness $W$ of \eqref{eq:witness}, with $\alpha=4/5$.
Every edge of the graph has $W_{ij}=-\alpha$, so
$\sum_{i,j}W_{ij}S_{ij}=-18\alpha d$, while $W_{ii}=1$ and
$p_i\le3\tau$ by \eqref{eq:width-popbounds}. Therefore
$$
 \Tr(WU)=\sum_ip_i+\frac{2(1-\varepsilon)}9\sum_{i,j}W_{ij}S_{ij}
 \le d\Bigl(3\tau-\frac{16}5(1-\varepsilon)\Bigr)
 =-\frac d5\,\bigl(16-15\tau-16\varepsilon\bigr)<0 ,
$$
by \eqref{eq:width-condition}. Since $W\in\LocPSD_d^k$ by
\cref{lem:tree-witness} and $\Tr(WU)<0$, \cref{cor:fw-necessary} gives
$(P,U,U)\notin\TCP_d^k$.

\emph{Step 3: choice of the parameters and conclusion.}
Besides the standing assumption $0<\varepsilon\le1$, the parameters
must satisfy \eqref{eq:not-eb-condition} (\cref{prop:factors-not-eb}),
\eqref{eq:tcp-condition} (Step 1) and \eqref{eq:width-condition}
(Step 2). Condition \eqref{eq:width-condition} forces $\tau<16/15$,
while \eqref{eq:not-eb-condition} forces $\varepsilon$ to be small
compared with $\tau-1$. These requirements are compatible: fix any
$\tau\in(1,16/15)$ and any $\varepsilon$ with
$$
 0<\varepsilon\le\frac{1-\tau^{-1}}6
 \qquad\text{and}\qquad
 \varepsilon<1-\frac{15}{16}\,\tau ,
$$
for instance $\tau=21/20$ and $\varepsilon=1/1000$. Then
\eqref{eq:not-eb-condition} and \eqref{eq:width-condition} hold by
construction, $\varepsilon<1/6<1$, and
$2\tau(1-\varepsilon)<2\tau<32/15<3$ gives \eqref{eq:tcp-condition}.
For these parameters, the factors are bistochastic PPT DOC channels by
\cref{prop:two-channels} and are not entanglement breaking by
\cref{prop:factors-not-eb}, while their composition
$\Phi_2\circ\Phi_1=\frac1{3r_d}\,\PhiT{P,U,U}$ lies in
$\EB_d\setminus\WEB_{d,k}$ by Steps~1 and~2; this is
\eqref{eq:unbounded-width}. Finally,
$\Phi_2\circ\Phi_1\in(\PPT_d\cpow{2}\cap\EB_d)\setminus\WEB_{d,k}$ and
$\WEB_{d,k'}\subseteq\WEB_{d,k}$ for every $k'\le k$, so no $k'\le k$
belongs to the set in \eqref{eq:width-function}; that is, $\wfn(d)>k$.
\end{proof}

\begin{remark}\label[remark]{rem:tcp-always}
The hypothesis \eqref{eq:tcp-condition} in Step~1 is sufficient but not
necessary; in fact, the composition $\Phi_2\circ\Phi_1$ is entanglement
breaking for every $\tau>1$ and $0<\varepsilon\le1$. Indeed, since
$AJ_d=3J_d$ and all entries of $A$ lie in $[0,1]$,
\[
 P=AR_\tau
 =3J_d+(\tau-1)AT+(\tau^{-1}-1)AT^{\trans}
 \ \ge\ \bigl(2+\tau^{-1}\bigr)J_d\ >\ 2J_d
\]
entrywise, where we used that the entries of $AT$ and $AT^{\trans}$ lie
in $[0,1]$. Put $c:=\frac{2(1-\varepsilon)}9$, so that $\off{U}=cS$
and $9c=2(1-\varepsilon)$. If $0<\varepsilon<1$, choose
\[
 d:=2(1-\varepsilon)\in(0,2),\qquad u:=v:=\sqrt d \ket \one ;
\]
if $\varepsilon=1$, choose $d:=1$ and again $u:=v:=\sqrt d \ket \one$.
Then $u,v$ are entrywise positive, $uu^{\trans}=dJ_d<P$ entrywise, and
\[
 H:=\Diag(u\odot v)+\off{U}
 =dI_d+cS
 \succeq\ (d-9c)I_d
 \succeq\ 0,
\]
where we used $\lammin(S)\ge-9$ from \eqref{eq:lps}; the final
inequality holds since $d=9c$ when $0<\varepsilon<1$, and $d=1$, $c=0$
when $\varepsilon=1$.
Thus \cref{lem:psd-core} yields $(P,U,U)\in\TCP_d$, and hence
$\Phi_2\circ\Phi_1\in\EB_d$. Therefore, failing
\eqref{eq:tcp-condition} only makes the particular certificate $H_0$
indefinite; it does not produce a non-entanglement-breaking composition.
\end{remark}

\begin{proof}[Proof of \cref{cor:width-growth}]
The smallest $R$ in \eqref{eq:witness-radius} satisfies
$R\le C_1\log(k+1)$ for an absolute constant $C_1$, since
\eqref{eq:witness-radius} already holds when
$(5/4)^{R+1}\ge146\,k$. A graph from \cref{prop:lps} on $d$ vertices
has girth at least $\frac23\log_{17}d=c_2\log d$. The construction of
\cref{subsec:channels} therefore applies whenever
$k\,C_1\log(k+1)<c_2\log d$, which holds for
$k=\lfloor c_3\log d/\log\log d\rfloor$ with $c_3>0$ small enough and
$d$ large. Thus $\wfn(d)>c_3\log d/\log\log d-1$ along the dimensions
$d=q(q^2-1)/2$ of \cref{prop:lps}.

For an arbitrary sufficiently large dimension $d$, put $y=(2d)^{1/3}$
and choose an admissible prime $q\in[y/2,y]$, as \cref{subsec:lps}
allows. The dimension $d'=q(q^2-1)/2$ satisfies $d'\le y^3/2=d$ and
$d'\ge(y/2)^3/4\ge d/16$, so $\log d'\ge\log d-\log16$. By
\cref{lem:width-monotone},
$$
 \wfn(d)\ \ge\ \wfn(d')\ \ge\ c_3\,\frac{\log d'}{\log\log d'}-1
 \ \ge\ c\,\frac{\log d}{\log\log d}
$$
for a suitable $c>0$ and every sufficiently large $d$.
\end{proof}

\begin{remark}\label[remark]{rem:size}
The dimensions produced by the proof of \cref{thm:unbounded-width} are
enormous: already for $k=3$, the smallest radius allowed by
\eqref{eq:witness-radius} is $R=25$, the girth must exceed $75$, and the
girth bound of \cref{prop:lps} guarantees this only for graphs with more
than $10^{100}$ vertices. For small $k$, the explicit construction of
\cref{subsec:fifty-six}, which excludes width three in dimension $56$,
is therefore not superseded by \cref{thm:unbounded-width}, although its
first factor is entanglement breaking.
\end{remark}

\begin{remark}\label[remark]{rem:cex}
The proof of \cref{thm:unbounded-width} detects large factor width through a matrix with unit diagonal, whose principal submatrices of size at most $k$ are positive semidefinite, and which pairs negatively with the coherence matrix of the composition (\cref{cor:fw-necessary}). The counterexample of \cite{gulati2026high} uses witnesses of the same kind, positive semidefinite on all principal submatrices of size at most $8r$. The new ingredient is the choice of the populations: one factor has population entries of order $t$ and $t^{-1}$ in opposite directions, $0<t<1$, which leaves the coherence matrix of the composition unchanged. After the coordinates are arranged along suitably ordered paths, letting $t\to0$ forces the diagonal parts of the vectors in any decomposition of Schmidt rank at most $r$ to be supported, in the limit, on copies of at most $8r$ of the original coordinates. The local witness then excludes Schmidt number at most $r$, and not only factor width at most $8r$; for $r=1$, this mechanism yields compositions of two PPT DOC maps that are not entanglement breaking.
\end{remark}

\section{Conclusion and open questions}\label{sec:questions}

We studied how compositions of diagonal orthogonal covariant (DOC) maps
behave with respect to entanglement breaking and positivity. By
introducing factor-width cones for the matrix triples that parametrize DOC
maps, we obtained simple criteria for several natural classes of such maps
and used them to analyze their compositions. In particular, we proved
that a PPT map sandwiched between two locally entanglement-breaking maps,
as well as any composition of four locally entanglement-breaking maps, is
entanglement breaking with factor width two. As a consequence, every PPT
DOC map has entanglement-breaking index at most three, and every locally
entanglement-breaking DOC map has index at most four, with the latter
bound being optimal. This is in sharp contrast with general PPT maps,
whose entanglement-breaking index can be arbitrarily large
\cite{correia2026ppt3,correia2026pptk}.

We also examined how complicated the entanglement-breaking decompositions
of two PPT DOC maps must be. Although width two is always enough for
three maps, we constructed pairs of PPT DOC maps whose composition is
entanglement breaking but requires arbitrarily large factor width, and
already in dimension $56$ width three is insufficient.

The question raised in the introduction has a negative answer: in the companion paper \cite{gulati2026high}, we construct two PPT DOC channels on $\M{22\,950}$ whose composition is not entanglement breaking. Hence the three-factor theorem is optimal for compositions of possibly different maps. Several questions remain open.
\begin{enumerate}
 \item Is $\Phi^2$ entanglement breaking for every PPT DOC map $\Phi$? Equivalently, is the bound $3$ on the entanglement-breaking index of PPT DOC maps attained? The answer is positive for $d\le5$ \cite{gulati2026high}. Without symmetry, the one-map and two-map versions of the PPT squared conjecture are equivalent, since an auxiliary classical bit can select the map to be applied \cite{Christandl2018}; this construction need not preserve diagonal orthogonal covariance.
 \item What is the smallest dimension $d$ in which two PPT DOC maps on $\M{d}$ can have a composition that is not entanglement breaking? It lies between $4$ and $22\,950$ \cite{Christandl2018,Chen2019,gulati2026high}.
 \item What is the growth rate of the width function $\wfn$ from \eqref{eq:width-function}? By \cref{cor:width-growth}, $c\log d/\log\log d\le\wfn(d)\le d$ for all sufficiently large $d$.
\end{enumerate}

\bibliographystyle{alpha}
\bibliography{references}
\end{document}